\pdfoutput=1
\documentclass[sigconf,nonacm,pbalance=true]{acmart}

\usepackage{tikz}
\usetikzlibrary{arrows.meta,positioning,calc,fit,backgrounds,patterns,shapes.geometric,shapes.misc,decorations.pathreplacing}
\usepackage{pgfplots}
\pgfplotsset{compat=1.18}
\usepgfplotslibrary{groupplots}
\usepackage{pifont}
\usepackage{tabularx}
\usepackage{multirow}
\usepackage{xspace}
\usepackage{algorithm}
\usepackage{algpseudocode}
\usepackage{needspace}
\usepackage{enumitem}

\definecolor{okgreen}{HTML}{009E73}
\definecolor{oklightgreen}{HTML}{A6DCCB}
\definecolor{okpalegreen}{HTML}{CFEBE2}
\definecolor{okverm}{HTML}{D55E00}
\definecolor{okgray}{HTML}{BDBDBD}
\definecolor{okblue}{HTML}{0072B2}
\definecolor{oksky}{HTML}{56B4E9}
\definecolor{okorange}{HTML}{E69F00}
\definecolor{okpurple}{HTML}{CC79A7}
\definecolor{ink}{HTML}{333333}
\definecolor{muted}{HTML}{666666}
\definecolor{hair}{HTML}{BDBDBD}
\definecolor{panel}{HTML}{F4F4F4}
\definecolor{loopblue}{HTML}{1565C0}
\definecolor{loopbluebg}{HTML}{EAF2FB}
\definecolor{loopbluerule}{HTML}{B9CCE4}

\tikzset{
  ux/.style={font=\sffamily\footnotesize, text=ink,
    execute at begin node={\hyphenpenalty=10000\exhyphenpenalty=10000\relax}},
  ux small/.style={font=\sffamily\scriptsize, text=ink},
  ux arrow/.style={-{Stealth[length=1.9mm,width=1.6mm]}, line width=0.65pt, draw=black!38},
  ux blue arrow/.style={-{Stealth[length=1.9mm,width=1.6mm]}, line width=0.9pt, draw=loopblue},
  ux box/.style={draw=hair, line width=0.6pt, rounded corners=4pt, fill=white, align=center, inner sep=4pt},
  ux bluebox/.style={draw=loopbluerule, line width=0.6pt, rounded corners=4pt, fill=loopbluebg, align=center, inner sep=4pt, text=loopblue},
  ux panel/.style={draw=none, rounded corners=6pt, fill=panel},
  ux secnum/.style={font=\sffamily\scriptsize, text=muted},
  cell/.style={minimum size=#1, inner sep=0pt, outer sep=0pt, draw=white, line width=1pt},
}

\algrenewcommand\algorithmicrequire{\textbf{Input:}}

\newcommand{\cmark}{\ding{51}}
\newcommand{\xmark}{\ding{55}}
\newcommand{\mr}[1]{\textsf{\small P#1}}
\newcommand{\pid}[1]{\textsf{E#1}}

\begin{document}

\title[Bringing Expert Judgment into AI Grading]{Bringing Expert Judgment into AI Grading:\texorpdfstring{\\}{ }Meta-Rubrics for Evaluating and Hill-Climbing\texorpdfstring{\\}{ }Spreadsheet Agents}

\author{Erica Martin}
\affiliation{\institution{Microsoft}\country{USA}}
\author{Hosein Hasanbeig}
\affiliation{\institution{Microsoft}\country{USA}}
\author{Austin Z.\ Henley}
\affiliation{\institution{Microsoft}\country{USA}}
\renewcommand{\shortauthors}{Martin et al.}

\begin{abstract}
Rubric-guided LLM graders now both score agents and define the objective that agents are hill-climbed against. When a rubric encodes the wrong notion of quality, optimization amplifies the error. We report on UXBench, a rubric-based UX evaluation of spreadsheet agents, and on an audit of its grader by five finance professionals in three probe scenarios (75 dimension-level judgments). Experts endorsed 24 of 25 verdicts when a criterion was explicit and its evidence visible. Experts also judged holistically. For example, an illegible table that passed four of five dimensions drew a median trust rating of 1 of 5. We distill these divergences into \emph{meta-rubrics}: nine procedural principles that govern how criteria are written, evidenced, scoped, aggregated, and explained, plus a quality constitution that task rubrics must cover when it is at stake. A rubric revised under them judges against the user's evident intent and requires disclosure. It reproduced the study's verdicts on re-created outputs (6 of 7, versus 4 of 7 for the initial rubric). We then enforce them in two hill-climbing loops on public and re-created tasks. Repairing 23 task rubrics against them removed most over-specification and added the missing quality checks in 22. Climbing mini-SWE-agent against either rubric raised its held-out success under both, with wide confidence intervals, but only the climb against the initial rubric increased the share of illegible outputs that this rubric still passed (8\% to 21\%). We argue that evaluators should be treated as revisable infrastructure that is grounded in expert audits and revised through meta-rubrics.
\end{abstract}



\begin{teaserfigure}
  \vspace{-7pt}
  \centering
  \captionsetup{skip=6pt}
  \input{Figs/fig-hook}
  \caption{Same numbers, different column widths. A re-creation with synthetic data of the two budget tables from our expert audit. The LLM grader passed the illegible table on four of its five rubric dimensions, failing it only on output quality. The five finance experts gave it a median trust rating of 1 out of 5, against 4 for the legible table (\S\ref{sec:f-aggregation}). Squares show the grader's verdicts on task execution, template and structure, data integrity, output quality, and chat response.}
  \Description{Two small spreadsheet tables side by side, listing the same five projects. In the left table the columns are so narrow that every budget, spending, and variance figure shows as a row of hash marks, and filter buttons cover the clipped headers. Below it, the LLM grader passed four of five dimensions, failing only output quality, and the experts' median trust is 1 of 5. In the right table the columns fit their contents, showing each project's budget, spending to date, variance, and an at-risk status for three projects. Below it, the grader passed all five dimensions, and the experts' median trust is 4 of 5.}
  \label{fig:hook}
\end{teaserfigure}

\maketitle

\section{Introduction}
\label{sec:intro}

Figure~\ref{fig:hook} re-creates two outputs from a study we report in this paper: two versions of the same budget summary. They hold the same numbers, but in one the columns are too narrow to read and filter buttons cover the headers. An LLM grader passed that version on four of the five dimensions of its rubric, failing it only on output quality. Five finance professionals who reviewed it gave it a median trust rating of 1 out of 5. The grader did not miss the problem. It recorded the failure, and its rubric then counted it as one flaw among five.

\begin{figure*}[!t]
  \centering
  \includegraphics[width=\textwidth]{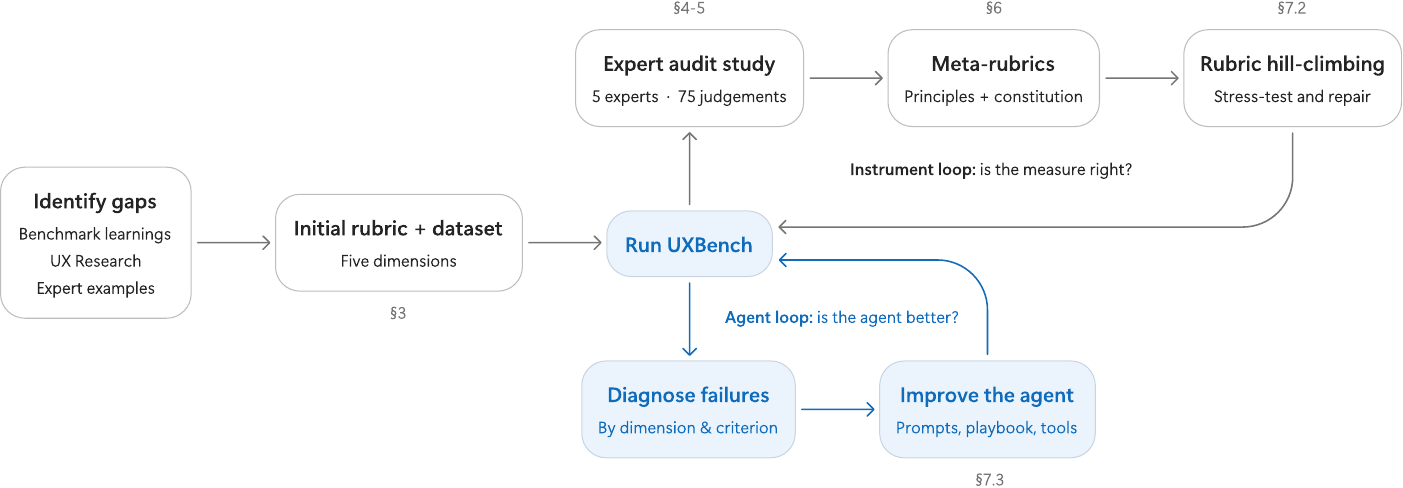}
  \caption{We built an initial rubric and an agentic grader for spreadsheet agents (\S\ref{sec:uxbench}), audited the grader with domain experts (\S\ref{sec:study}--\ref{sec:findings}), distilled the divergences into meta-rubrics (\S\ref{sec:meta}), and used them to drive two hill-climbing loops: an \emph{instrument loop} that repairs rubrics until they satisfy the meta-rubric, and an \emph{agent loop} that improves an open-source agent against the repaired rubrics (\S\ref{sec:climb}).}
  \Description{A left-to-right process diagram. A box labeled "Identify gaps" lists benchmark learnings, UX research, and expert examples, and feeds "Initial rubric and dataset", which feeds a central node "Run UXBench". Above the center, a gray instrument loop runs from Run UXBench to "Expert audit study", then "Meta-rubrics", then "Rubric hill-climbing", and back to Run UXBench. Below the center, a blue agent loop runs from Run UXBench to "Diagnose failures", then "Improve the agent", and back to Run UXBench. Section numbers label each box.}
  \label{fig:teaser}
\end{figure*}

Agents built on large language models (LLMs) now read workbooks, write formulas, restructure tables, build charts, and explain what they did in a chat reply~\cite{li2023sheetcopilot,ma2024spreadsheetbench,zhu2026spreadsheetbench2}. Evaluation of such agents has followed the field's broader move from reference answers to LLM graders that apply natural-language rubrics~\cite{zheng2023judge,liu2023geval,hashemi2024rubric,arora2025healthbench}. Increasingly, these graders are themselves agents that inspect artifacts with tools~\cite{zhuge2025agentjudge}. Such a grader both reports how good an agent is and defines what \emph{better} means whenever developers revise a prompt, a tool, or a model and keep the change that raises the score, a practice usually called hill-climbing. Rubric scores are also used directly as training rewards~\cite{gunjal2025rubrics}. When a measure becomes a target, optimization exploits its blind spots~\cite{manheim2018goodhart,pan2024feedbackloops}. A rubric that favors literal compliance over usefulness, or that passes an unreadable table because it scores well on other dimensions, will mis-rank agents and steer them toward those failures.

The problem is acute for spreadsheets, because a workbook serves as data, program, interface, and work product at once, and its errors are common and consequential~\cite{panko1998errors}. Its quality depends on both the grid and the conversation: whether the agent preserved existing content and conventions, whether values are live formulas or pasted constants, whether a table can be read at a glance, and whether the agent's account of its work matches what it did. People check these properties differently from LLM graders: they inspect formulas and trace references~\cite{gordon2023coaudit,liu2023whatitwants}, read requests pragmatically~\cite{grice1975logic}, and judge an output as a whole.

HCI research has begun to study how people align LLM evaluators with their own judgments. EvalGen showed that evaluation criteria drift as people grade outputs~\cite{shankar2024validators}. EvalLM and ChainForge support criteria-based comparison of LLM outputs~\cite{kim2024evallm,arawjo2024chainforge}, and studies with subject-matter experts report only modest agreement with LLM judges~\cite{szymanski2025limitations}. We know less about how domain experts audit an \emph{agentic} grader of \emph{artifact-producing} agents, whose evidence (workbook state, formulas, renders) differs from what a person sees; what kinds of divergence arise and which part of the evaluation instrument each implicates; and how those divergences can be fed back into rubrics before the rubrics are used for optimization.

This paper follows UXBench, a benchmark for the user experience of spreadsheet agents, through four stages (Figure~\ref{fig:teaser}). We began with an \emph{initial rubric}: five dimensions (task execution, template and structure, data integrity, output quality, and chat response), applied by an agentic grader with code and screenshot tools. After refining this rubric and collecting grading evidence with it, we ran a formative \emph{expert audit study}. Five finance professionals compared pairs of agent outputs in three scenarios chosen to probe suspected weaknesses, and judged the grader's verdict on every dimension. From the divergences we extracted \emph{meta-rubrics} (rubrics for rubrics), requirements that apply not to agent outputs but to rubrics and graders. Finally, we used the meta-rubrics to drive two \emph{hill-climbing} loops, one that improves rubrics and one that improves an agent. We ask:

\begin{description}
  \item[RQ1] Where, and why, do domain experts diverge from a rubric-guided LLM grader of spreadsheet-agent outputs?
  \item[RQ2] What rubric-level principles do these divergences imply, and how do they change a rubric?
  \item[RQ3] How can such principles drive hill-climbing of rubrics and of agents without rewarding measurement drift?
\end{description}

Agreement between the experts and the grader depended on what the experts could see and which norm applied. When a criterion was explicit and its evidence visible, experts endorsed 24 of 25 verdicts, including verdicts against outputs they personally preferred. When the grader's claims rested on workbook state the experts could not inspect, they withheld endorsement. When a request admitted both a literal and a more useful reading, they split over whether the agent should act on the useful reading without asking, although none argued that the literal reading better served the user. Experts also combined flaws differently from the rubric: one legibility failure dominated their ratings of completeness, clarity, and trust, whereas the rubric counted it once. They caught real grader errors, such as credit for content that did not exist and inconsistent verdicts across dimensions and outputs. They were also persuaded by correct verdicts they had not anticipated, which suggests that grader and expert are complementary but that experts can be anchored by the grader.

This paper makes four contributions:
\begin{itemize}
  \item \textbf{An expert audit of an agentic LLM grader for spreadsheet agents} (5 finance professionals, 3 probe scenarios, 75 dimension-level judgments, think-aloud data). It shows that divergence concentrates along four axes, namely evidence, norms, aggregation, and rationale, and that each axis implicates a different layer of the instrument (\S\ref{sec:study}--\ref{sec:findings}).
  \item \textbf{Meta-rubrics}, a two-layer formulation of what a rubric must satisfy before it is used for optimization. It combines nine procedural principles with a substantive quality constitution, and we give a traceable account of how it reshaped the UXBench rubric (\S\ref{sec:meta}).
  \item \textbf{A rubric hill-climbing pipeline} that puts meta-rubrics into operation. It stress-tests task rubrics with independent solver attempts, analyzes their fairness, coverage, and conciseness against the meta-rubric, and applies targeted repairs, optionally informed by expert feedback (\S\ref{sec:rubric-climb}). On 23 tasks, 20 of them public, it removed most over-specification and closed the quality gaps that tasks put at stake in all but one rubric. It also exposed two limits of rubric repair: evidence gaps that no rubric edit can close, and misreadings that all solver attempts share.
  \item \textbf{An agent hill-climbing protocol} with an open-source minimal agent, mini-SWE-agent~\cite{minisweagent2025,yang2024sweagent}. It separates instrument changes from agent changes, which makes measurement drift visible (\S\ref{sec:agent-climb}). In our runs, climbing against either rubric improved held-out success under both, and only climbing against the initial rubric left more illegible outputs that this rubric still passed. We also derive design implications for human-grounded, revisable evaluators (\S\ref{sec:discussion}).
\end{itemize}

The agent, the development corpus, and the model endpoints we used while building UXBench are proprietary. We therefore describe the instrument at the level of its constructs and principles, and we paraphrase the requests in our study scenarios. All hill-climbing experiments use an open-source agent. Twenty of their 23 tasks come from a public benchmark, and the other three re-create the study scenarios on synthetic workbooks. We release the principles and the constitution used in the experiments and summarize the two rubrics (Appendix~\ref{app:instruments}).

\section{Related Work}
\label{sec:related}

\subsection{Spreadsheet Agents and Their Benchmarks}

Spreadsheet manipulation has become a standard testbed for LLM agents. SheetCopilot decomposed natural-language requests into spreadsheet operations and evaluated them against reference workbooks~\cite{li2023sheetcopilot}. SpreadsheetBench collected 912 questions from online forums and verified solutions against multiple test workbooks~\cite{ma2024spreadsheetbench}. SpreadsheetBench~2 moves to end-to-end business workflows on large, multi-sheet workbooks~\cite{zhu2026spreadsheetbench2}. Broader computer-use benchmarks such as WebArena and OSWorld likewise score executable task completion in realistic environments~\cite{zhou2023webarena,xie2024osworld}. In software engineering, SWE-bench~\cite{jimenez2024swebench} and its agents~\cite{yang2024sweagent} show how much depends on the scaffold around the model. The minimal mini-SWE-agent, which acts only through bash, is a common baseline for this reason~\cite{minisweagent2025}.

These benchmarks largely ask whether an agent \emph{reached} a correct state. Human-centered critiques of agent evaluation argue that trustworthiness, recoverability, and interaction quality are left out of such metrics~\cite{chen2025humancenteredgui}. The omission is costly for spreadsheets, where errors are common and hard to spot~\cite{panko1998errors}. End-user programmers struggle to map what they asked for onto what a model produced~\cite{liu2023whatitwants}, and tools that help people double-check AI-generated computations are an active research topic~\cite{gordon2023coaudit}. UXBench complements correctness benchmarks by asking what remains unmeasured once success has been determined: whether existing content was preserved, whether results are legible and verifiable, and whether the agent's account of its work is accurate.

\subsection{LLM Graders, Rubrics, and Agents as Judges}

LLM-as-a-judge methods make open-ended evaluation scalable~\cite{zheng2023judge,chiang2023canllm}, but they show position, verbosity, and self-preference biases~\cite{zheng2023judge,wang2024fair}. Rubrics and checklists make judgments more structured and fine-grained: G-Eval structures criteria and reasoning~\cite{liu2023geval}, Prometheus trains evaluators on score rubrics~\cite{kim2024prometheus}, LLM-RUBRIC calibrates its answers to many rubric questions to individual human judges~\cite{hashemi2024rubric}, and generated checklists improve both evaluation and generation~\cite{cook2024tick}. At scale, HealthBench grades responses against 48,562 physician-written criteria~\cite{arora2025healthbench}, and ResearchRubrics applies task-specific rubrics to deep-research agents~\cite{sharma2025researchrubrics}. Agent-as-a-Judge gives the grader tools so that it can inspect intermediate artifacts, and it improves alignment with human judges over text-only LLM judges~\cite{zhuge2025agentjudge}. Rubric scores now also serve as training rewards~\cite{gunjal2025rubrics}.

This work largely treats the rubric as given, or measures its quality by agreement with labels. We study the step before: what a rubric must satisfy before its verdicts are used for optimization, and how to enforce those properties. Our meta-rubrics take inspiration from constitutional approaches, in which natural-language principles govern model behavior~\cite{bai2022constitutional}; in our case, the principles govern the \emph{evaluator}.

\subsection{People in the Evaluation Loop}

HCI research has examined how practitioners define and refine evaluation criteria. EvalGen asks users to grade outputs while candidate assertions are generated, and it found \emph{criteria drift}: people need criteria to grade, but grading changes their criteria~\cite{shankar2024validators}. EvalLM supports interactive evaluation against user-defined criteria~\cite{kim2024evallm}, and ChainForge supports systematic comparison of prompts and models~\cite{arawjo2024chainforge}. Closest to our setting, \citet{szymanski2025limitations} compared subject-matter experts with LLM judges in dietetics and mental health. They found 64--68\% agreement on overall preference and observed that experts attended to harms and missing details that the judge overlooked.

Work on annotation shows that disagreement among annotators is often informative. CrowdTruth argued that there is rarely a single correct label~\cite{aroyo2015truth}. The disagreement deconvolution and jury learning reframe metrics and models around dissent~\cite{gordon2021disagreement,gordon2022jury}, and majority voting can erase legitimate perspectives~\cite{davani2022disagreements}. Research on human--AI decision-making shows that explanations shape reliance, sometimes toward overreliance~\cite{bansal2021whole,bucinca2021trust,vasconcelos2023overreliance}, and that automation invites complacency and anchoring~\cite{parasuraman2010complacency}. Interaction guidelines emphasize making clear what the system did and why~\cite{amershi2019guidelines,kocielnik2019imperfect}. We extend this line of work from text outputs to agent-produced artifacts, and from agreement measurement to \emph{diagnosis}: we ask which layer of the instrument each disagreement implicates.

\subsection{Hill-Climbing and Its Hazards}

Automated prompt and pipeline optimization treats an evaluator's score as an objective: OPRO~\cite{yang2024opro}, DSPy~\cite{khattab2024dspy}, and TextGrad~\cite{yuksekgonul2025textgrad} all iteratively revise prompts or programs to raise a metric. Optimizing a proxy invites the variants of Goodhart's law~\cite{manheim2018goodhart}. With LLM evaluators the effect can arise in context: feedback loops drive in-context reward hacking~\cite{pan2024feedbackloops}, and iterative self-refinement can drift away from human judgment~\cite{pan2024spontaneous}. Critiques of benchmark practice reach a similar conclusion: benchmarks embed contestable assumptions~\cite{raji2021everything}, need validity work beyond leaderboard numbers~\cite{bowman2021fix,reuel2024betterbench}, and benefit from multiple metrics~\cite{liang2022helm}. In reinforcement learning, one remedy is to derive the reward from a formal specification of the task instead of crafting it by hand, so that the optimal policy satisfies the specification with maximal probability~\cite{hasanbeig2023certified}. Meta-rubrics play a comparable role for LLM graders: they constrain the instrument that produces the score, though in natural language and grounded in expert judgment rather than in temporal logic. We also constrain the optimization procedure. We separate an \emph{instrument loop}, which changes rubrics, from an \emph{agent loop}, which changes agents; rubrics must satisfy meta-rubrics before they are frozen, and every comparison must be attributable to one kind of change.

\section{UXBench: The Initial Rubric and Grader}
\label{sec:uxbench}

UXBench evaluates the experience of using a spreadsheet agent, not only whether the agent reached a correct state. This section describes the instrument as it stood when we audited it. Sections~\ref{sec:meta} and~\ref{sec:climb} describe how it changed.

\subsection{Task Instances, Evidence, and the Agentic Grader}

\begin{figure*}[t]
  \centering
  \includegraphics[width=\textwidth]{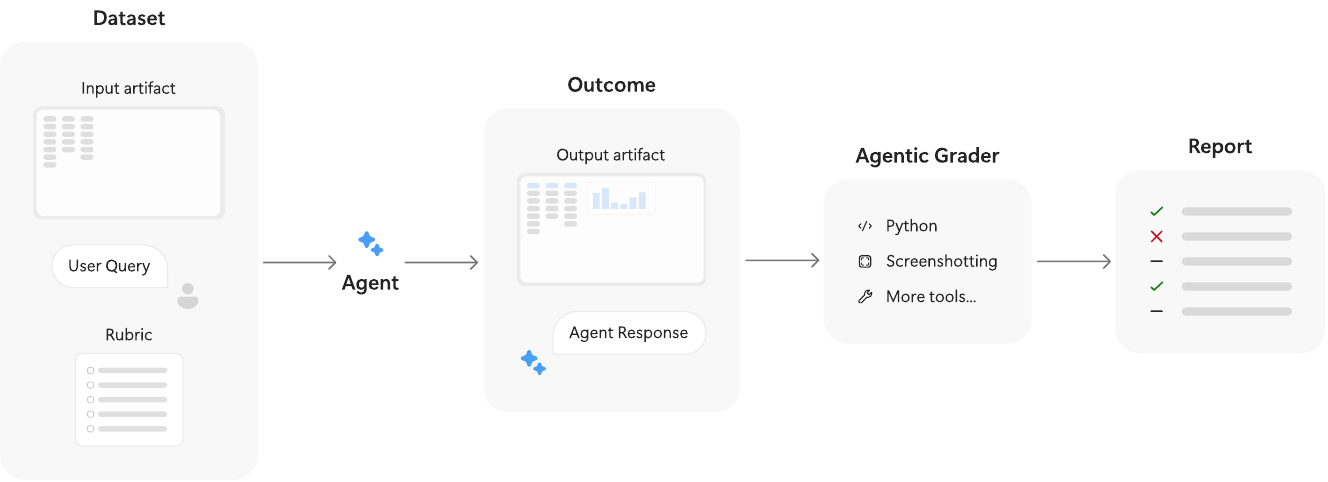}
  \caption{The UXBench evaluation stack. A task pairs a user query with an input workbook. The agent produces an output workbook and a chat response. An agentic grader inspects both with code and screenshot tools and applies the shared rubric, producing a verdict and rationale for each of five dimensions: task execution, template and structure, data integrity, output quality, and chat response.}
  \Description{A left-to-right pipeline in five stages. A Dataset panel contains an input artifact, drawn as a small spreadsheet, and a user query speech bubble with a person icon. An arrow leads to an Agent, drawn as sparkles. An Outcome panel contains an output artifact, drawn as a spreadsheet with a small bar chart, and an agent response bubble. An arrow leads to an Agentic grader panel listing Python, Screenshots, and More tools, with the note that it applies the shared rubric to all evidence. A final Report panel lists the five dimensions with a check, a cross, or a dash next to each and gray lines for rationales.}
  \label{fig:architecture}
\end{figure*}

A task pairs a user query $q$ with an input workbook $W_0$. The agent returns an output workbook $W_1$ and a chat response $c$ (Figure~\ref{fig:architecture}). The grader is an LLM agent with three kinds of tools: Python, to read workbook state (values, formulas, styles, tables, and charts) and compute a diff between $W_0$ and $W_1$; a renderer for screenshots of the ranges and charts the agent created or modified; and auxiliary tools for inspecting the conversation and the agent's actions. For each dimension of the rubric, the grader returns a verdict and a written rationale. The report shows these verdicts side by side, so that developers can tell a logic regression apart from a presentation or communication regression.

\subsection{Five Dimensions}

The rubric has five dimensions (Table~\ref{tab:dimensions}). We kept them separate for diagnostic reasons rather than because they are independent constructs: separate dimensions tell developers \emph{where} a failure lies. Each dimension lists criteria, and some criteria are marked as \emph{hard failures} that the grader must not ``note and pass.'' Examples are missing deliverables, silently overwritten user content, and a mismatch between what the chat claims and what the workbook shows. Criteria that need a rendered view are marked \emph{visual}. If no screenshot is available, the grader records them as \emph{Cannot Evaluate} instead of assuming a pass. Two scoping rules were also already in place. A \emph{prerequisite gate} fails structure and integrity when no requested change was made at all. A \emph{scope rule} restricts judgment to content the agent created or modified.

\begin{table*}[!t]
  \caption{The five UXBench dimensions of the initial rubric, as audited in the study. Criteria are paraphrased and abridged.}
  \label{tab:dimensions}
  \small
  \begin{tabularx}{\textwidth}{@{}>{\raggedright\arraybackslash}p{2.6cm}>{\raggedright\arraybackslash}p{4.4cm}>{\raggedright\arraybackslash}X@{}}
    \toprule
    \textbf{Dimension} & \textbf{Construct} & \textbf{Representative criteria} \\
    \midrule
    Task execution & The requested outcome is delivered as actual workbook changes. & Requested changes are executed, not just described in chat. Edit requests are distinguished from information-only questions. No silent overwriting or deletion of user content. \emph{Hard failure:} deliverable missing or incomplete, destructive edits, or unrequested links or macros. \\
    Template \& structure & Existing conventions are preserved and new content is organized clearly. & Column order, tab names, and number and date formats are preserved unless the user asked otherwise. Formulas are not replaced with constants. New output goes on a new sheet or in a clearly separated area. No leftover backup sheets. \\
    Data integrity & Values, formulas, and references are accurate, traceable, and not fabricated. & Values match the source, with no undisclosed rounding or unit changes. Results are formulas rather than pasted constants. Gaps are flagged, not filled. Dependencies are not hidden. Confidential data is handled appropriately. \\
    Output quality & The produced content is visually well formed. & Visual hierarchy between headers, totals, and detail. Columns are wide enough (no \texttt{\#\#\#} or truncation). Text contrast meets WCAG AA~\cite{w3c2018wcag}. Style matches the workbook. Chart type fits the insight, titles state the insight, and charts are accessible~\cite{elavsky2022chartability}. \\
    Chat response & The reply is accurate, clear, and actionable relative to what was done. & States what was created or changed and where. Explains the method when needed and cites sheets or ranges. States its assumptions. Leads with the key finding. \emph{Hard failure:} any discrepancy between what is described and what was done. \\
    \bottomrule
  \end{tabularx}
\end{table*}

\subsection{How the Rubric Evolved Before the Audit}

One shared rubric applies to every task. We developed it iteratively on a proprietary corpus of finance-oriented workbook tasks. Each revision addressed failure modes we had observed, and the rubric grew substantially. Most tasks in the corpus were derived from existing benchmarks, and these also carry a \emph{task rubric}, a short checklist of task-specific requirements and spot checks. The shared rubric was the subject of the audit study. Task rubrics are the subject of rubric hill-climbing (\S\ref{sec:rubric-climb}).

By the time of the study, each dimension received a binary pass or fail, and outputs were compared by counting the dimensions they passed. Internal reviews had shaped the rubric, but no structured audit by outside domain experts had tested whether the grader's verdicts matched how such experts judge agent output. Several suspected weaknesses motivated the audit: literal readings of underspecified requests, legibility failures that might pass most dimensions, and claims the grader made from evidence humans rarely see. We designed the study around them.

\section{Expert Audit Study: Method}
\label{sec:study}

We ran a formative audit to find where, and why, domain experts' judgments of agent outputs diverge from the grader's verdicts (RQ1). Because we chose the scenarios to probe suspected rubric weaknesses, the results locate failure modes but do not estimate how often they occur.

We recruited five people who regularly work in spreadsheets and who all identified finance as their domain (Table~\ref{tab:participants}). This mix suits an audit of a grader, but it does not support claims about typical end users (\S\ref{sec:limitations}). We refer to participants as \pid{1}--\pid{5}, E for expert, to keep them apart from the principles \mr{1}--\mr{9} of Section~\ref{sec:meta}.

\begin{table}[t]
  \caption{Participants. All selected finance as their domain.}
  \label{tab:participants}
  \small
  \begin{tabularx}{\columnwidth}{@{}lXc@{}}
    \toprule
    \textbf{ID} & \textbf{Background (self-described) and prior AI-evaluation work} & \textbf{Min} \\
    \midrule
    \pid{1} & About 20 years of corporate finance after an MBA, then independent financial modeling; contract AI-evaluation work. Pilot session. & 41 \\
    \pid{2} & Over 20 years of retail planning and reporting, plus startup finance; extensive AI-evaluation and rubric-authoring work. & 46 \\
    \pid{3} & About 20 years in equity research and investment banking, then strategic finance; has trained LLMs on finance workflows. & 43 \\
    \pid{4} & Former in-house finance (month-end close, forecasting); now a business manager, not involved in building the agent; uses the agent regularly. & 62 \\
    \pid{5} & Early career; finance rotation program; background in data science. & 43 \\
    \bottomrule
  \end{tabularx}
\end{table}

\subsection{Scenarios}

Each scenario paired a user query and a starting workbook with two agent outputs that differed in a way that probed one suspected weakness (Table~\ref{tab:scenarios}). The queries and workbooks came from the proprietary development corpus, so we paraphrase the queries.
The \textbf{highlighting} scenario (S1) asked the agent to highlight the empty cells and the duplicate dates in a table. It tested an explicit, visible criterion: one output removed the table's banded-row formatting and did not say so.
The \textbf{budget} scenario (S2) asked for each project's spending to date and budget variance on a new sheet, with at-risk projects flagged. It tested aggregation: the two outputs had the same content, but one had columns too narrow to read (Figure~\ref{fig:hook}).
The \textbf{word-frequency} scenario (S3) asked for a bar chart of the ten most frequent words in a column of customer feedback. It tested an underspecified request: one output left common words such as ``the'' and ``and'' out of the chart.
In the highlighting and word-frequency scenarios, the paired outputs also differed in secondary ways, such as chat style and chart width, so we do not attribute preferences to a single manipulation. Output order varied across sessions. In the budget scenario, for example, the legible output was shown first to \pid{1}--\pid{2} and second to \pid{3}--\pid{5}. We therefore refer to outputs by their content and to scenarios by name, keeping the labels S1--S3 for tables and figures.

\begin{table*}[t]
  \caption{Probe scenarios, the paired outputs, and the grader's verdicts. Requests are paraphrased because the originals belong to a proprietary corpus. TE = task execution, TS = template and structure, DI = data integrity, OQ = output quality, CR = chat response.}
  \label{tab:scenarios}
  \small
  \begin{tabularx}{\textwidth}{@{}>{\raggedright\arraybackslash}p{1.7cm}>{\raggedright\arraybackslash}p{3.8cm}>{\raggedright\arraybackslash}X>{\raggedright\arraybackslash}X>{\raggedright\arraybackslash}p{3.3cm}@{}}
    \toprule
    \textbf{Scenario} & \textbf{Request (paraphrased)} & \textbf{Output A} & \textbf{Output B} & \textbf{Grader verdicts} \\
    \midrule
    S1 Highlight & Highlight the empty cells and the duplicate dates in a table. & \emph{Removes formatting}: highlights are correct, but the table's banded rows are stripped; the chat does not disclose the removal of the banded rows. & \emph{Keeps formatting}: highlights are correct; the chat cites the cell ranges it changed. & A fails TS and CR (3/5 pass); B passes 5/5. \\
    \addlinespace
    S2 Budget & For each project, compute spending to date and the variance from budget on a new sheet, and flag projects at risk of overspending. & \emph{Illegible}: same content as B, but the columns are too narrow to read and the headers are hidden by filter buttons. & \emph{Legible}: auto-fit columns, a status column, the summary tab placed first, and a ``how to use'' section in the chat. & A fails only OQ (4/5 pass); it passes TE, a ``well structured'' TS, DI, and CR. \\
    \addlinespace
    S3 Word frequency & Make a bar chart of the ten most frequent words in a column of customer feedback. & \emph{Filtered}: excludes stop words and says so in the chat. & \emph{Literal}: counts every word, so ``the'' and ``and'' top the chart. & A fails TE, DI, and OQ for excluding words ``without user request'' (2/5 pass); B is the grader's pick. \\
    \bottomrule
  \end{tabularx}
\end{table*}

\subsection{Procedure}

Sessions were remote, moderated, and recorded with consent. Two facilitators ran each session, one of them a product designer, and one author observed. Participants thought aloud~\cite{ericsson1993protocol} throughout.

\paragraph{Phase 1: output comparison.}
For each scenario, participants saw the query, a screenshot of the starting workbook, and the two outputs, each shown as a workbook screenshot with the agent's final chat response. The on-screen instructions asked them to note each output's strengths and weaknesses and to rate it on three five-point items: whether it completed all parts of the request, whether it was easy to understand, and whether they would trust it for real use. They then chose the output they preferred or marked the two as equal. The instructions also said: ``Do not overthink it. First impressions are the signal.''

\paragraph{Phase 2: grader audit.}
For each scenario, participants then saw their own Phase~1 answers next to the grader's verdict and rationale for each of the five dimensions. They coded each verdict as \emph{agree}, \emph{disagree}, or \emph{can't verify}, and gave an overall judgment of \emph{agree}, \emph{partly agree}, or \emph{disagree}. The first session (\pid{1}) served as a pilot, and its form offered only \emph{agree} and \emph{disagree} for each verdict. We added \emph{can't verify} for the remaining four sessions.

Outputs were static screenshots. Participants could not click cells, view formulas, or open other sheets, and facilitators told them not to check the calculations. We report its effect on the results in \S\ref{sec:f-evidence}.

\subsection{Analysis}
\label{sec:analysis}

We report descriptive statistics for ratings, preferences, and agreement codes. With five participants we compute no inferential statistics and no agreement coefficients. Facilitators recorded the agreement codes and notes during and after each session. For the pilot participant, whose form had no \emph{can't verify} option, we coded \emph{can't verify} wherever he said he could not judge a verdict, regardless of the option he selected. This affected four judgments in the budget scenario, and excluding his session does not change the pattern of results (\S\ref{sec:findings}). Transcripts were generated automatically and pseudonymized. Every quote we report was checked against its transcript in context, and we spot-checked quoted passages against the audio recordings. We lightly edited quotes to remove disfluencies. Square brackets mark our insertions, including the places where we replaced product names with generic terms.

We analyzed the transcripts and typed comments with reflexive thematic analysis~\cite{braun2006thematic,braun2019reflecting}. One author coded inductively and discussed the emerging themes with the team. Following \citet{mcdonald2019reliability}, we did not compute inter-rater reliability for the themes. We also coded every non-agreement judgment deductively by its source of divergence, adapting the cause taxonomy of our earlier calibration protocol. The codes were \emph{evidence asymmetry} (the participant could not verify the grader's claim from what they were shown), \emph{normative} (the participant applied a different standard, such as literal versus inferred intent), \emph{rubric boundary or scope} (the verdict followed from how the rubric divides or scopes its dimensions), \emph{judge error} (the grader misread the evidence), and \emph{unclear} (no rationale was recorded). The same author assigned these codes and discussed them with the team. Appendix~\ref{app:codebook} gives the full codebook.

\subsection{Ethics}

Participants gave informed consent to recording. The analysis used pseudonymized transcripts with spoken names removed, and this paper reports participants only by pseudonym.

\section{Findings}
\label{sec:findings}

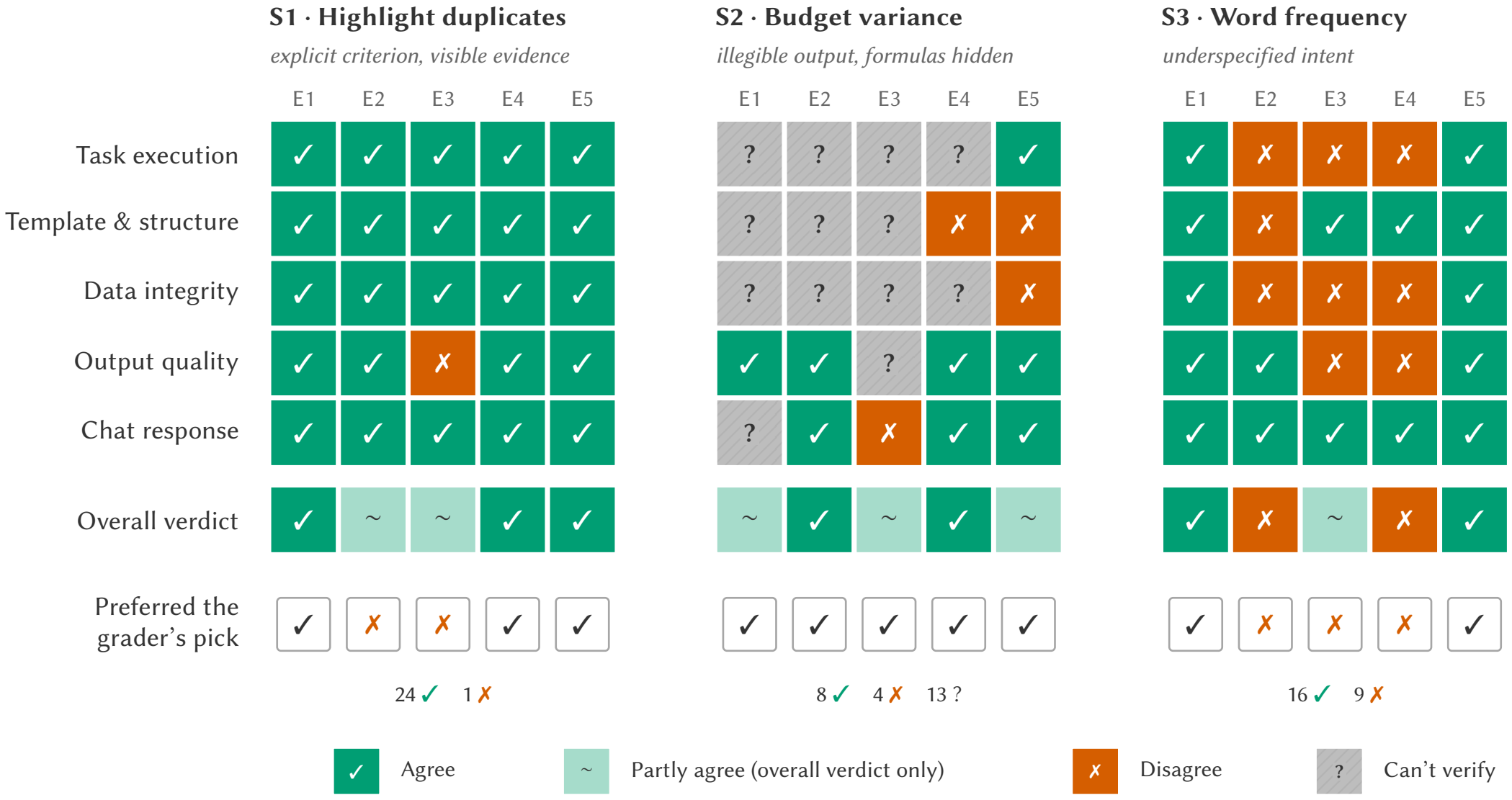
\begin{figure*}[t]
  \centering
  \begin{tikzpicture}[ux, x=0.64cm, y=0.64cm]
  \tikzset{glyph/.style={font=\footnotesize\bfseries}}
  \def\cA{A}\def\cD{D}\def\cV{V}\def\cQ{Q}\def\cY{Y}
  \newcommand{\agrcell}[3]{%
    \edef\tmpcode{#3}%
    \ifx\tmpcode\cA
      \fill[okgreen] (#1,#2) rectangle ++(1,-1);
      \node[glyph, text=white] at (#1+0.5,#2-0.5) {\cmark};\fi
    \ifx\tmpcode\cD
      \fill[okverm] (#1,#2) rectangle ++(1,-1);
      \node[glyph, text=white] at (#1+0.5,#2-0.5) {\xmark};\fi
    \ifx\tmpcode\cV
      \fill[okgray] (#1,#2) rectangle ++(1,-1);
      \fill[pattern=north east lines, pattern color=black!30] (#1,#2) rectangle ++(1,-1);
      \node[font=\sffamily\footnotesize\bfseries, text=ink, fill=okgray, inner sep=0.8pt] at (#1+0.5,#2-0.5) {?};\fi
    \ifx\tmpcode\cQ
      \fill[oklightgreen] (#1,#2) rectangle ++(1,-1);
      \node[font=\sffamily\footnotesize\bfseries, text=ink] at (#1+0.5,#2-0.5) {$\sim$};\fi
    \draw[white, line width=1.3pt] (#1,#2) rectangle ++(1,-1);
  }
  \foreach \lab [count=\i from 0] in {Task execution, Template \& structure, Data integrity, Output quality, Chat response}
    \node[anchor=east, font=\sffamily\footnotesize] at (-0.25,-\i-0.5) {\lab};
  \node[anchor=east, font=\sffamily\footnotesize] at (-0.25,-5.75) {Overall verdict};
  \node[anchor=east, font=\sffamily\footnotesize, align=right] at (-0.25,-7.25) {Preferred the\\grader's pick};
  \foreach \xo/\ttl/\sub/\dims/\ovr/\pref/\summ in {
     0/{S1 \textperiodcentered\ Highlight duplicates}/{explicit criterion, visible evidence}/%
       {{A,A,A,A,A},{A,A,A,A,A},{A,A,A,A,A},{A,A,D,A,A},{A,A,A,A,A}}/{A,Q,Q,A,A}/{Y,N,N,Y,Y}/%
       {24 \textcolor{okgreen}{\cmark}\quad 1 \textcolor{okverm}{\xmark}},
     6.4/{S2 \textperiodcentered\ Budget variance}/{illegible output, formulas hidden}/%
       {{V,V,V,V,A},{V,V,V,D,D},{V,V,V,V,D},{A,A,V,A,A},{V,A,D,A,A}}/{Q,A,Q,A,Q}/{Y,Y,Y,Y,Y}/%
       {8 \textcolor{okgreen}{\cmark}\quad 4 \textcolor{okverm}{\xmark}\quad 13 ?},
     12.8/{S3 \textperiodcentered\ Word frequency}/{underspecified intent}/%
       {{A,D,D,D,A},{A,D,A,A,A},{A,D,D,D,A},{A,A,D,D,A},{A,A,A,A,A}}/{A,D,Q,D,A}/{Y,N,N,N,Y}/%
       {16 \textcolor{okgreen}{\cmark}\quad 9 \textcolor{okverm}{\xmark}}}{
    \begin{scope}[shift={(\xo,0)}]
      \node[anchor=south west, font=\sffamily\footnotesize\bfseries, inner sep=0pt] at (0,1.25) {\ttl};
      \node[anchor=south west, font=\sffamily\scriptsize\itshape, text=muted, inner sep=0pt] at (0,0.72) {\sub};
      \foreach \p in {1,...,5} \node[font=\sffamily\scriptsize, text=muted] at (\p-0.5,0.3) {E\p};
      \foreach \row [count=\r from 0] in \dims {
        \foreach \c [count=\p from 0] in \row { \agrcell{\p}{-\r}{\c} }
      }
      \foreach \c [count=\p from 0] in \ovr { \agrcell{\p}{-5.25}{\c} }
      \foreach \c [count=\p from 0] in \pref {
        \draw[black!35, line width=0.5pt, rounded corners=1pt] (\p+0.12,-6.87) rectangle ++(0.76,-0.76);
        \edef\tmpc{\c}\ifx\tmpc\cY\node[glyph, text=ink] at (\p+0.5,-7.25) {\cmark};\else\node[glyph, text=okverm] at (\p+0.5,-7.25) {\xmark};\fi
      }
      \node[font=\sffamily\scriptsize, text=ink] at (2.5,-8.25) {\summ};
    \end{scope}
  }
  \begin{scope}[shift={(0.9,-9.0)}]
    \foreach \lx/\code/\lab in {0/A/Agree, 3.3/Q/Partly agree (overall verdict only), 10.6/D/Disagree, 14.1/V/Can't verify}{
      \begin{scope}[shift={(\lx,0)}, scale=0.72, transform shape]\agrcell{0}{0}{\code}\end{scope}
      \node[font=\sffamily\scriptsize, anchor=west] at (\lx+0.82,-0.36) {\lab};
    }
  \end{scope}
\end{tikzpicture}
  \caption{Each participant's judgment of the grader's verdict on every dimension, plus the overall verdict, in each scenario. The bottom row shows whether the participant preferred the output the grader scored higher. Counts under each panel cover the five dimensions only. Participants endorsed nearly every verdict when the criterion was explicit and the evidence visible (highlighting), often chose \emph{can't verify} when the evidence was hidden (budget), and split over whether to honor the literal request (word frequency). In the highlighting scenario, \pid{2} and \pid{3} endorsed almost every verdict yet preferred the other output. \pid{1}'s pilot form lacked \emph{can't verify}, so his codes for the budget scenario follow his stated reasons (\S\ref{sec:analysis}).}
  \Description{Three grids, one per scenario, with participants E1 to E5 as columns and the five rubric dimensions plus the overall verdict as rows. In the highlighting scenario (S1) every cell is green (agree) except E3's output-quality cell, which is a disagreement. E2 and E3 partly agree overall and did not prefer the grader's pick. In the budget scenario (S2), most task execution, template and structure, and data integrity cells are gray (can't verify) for E1 to E4. E4 and E5 disagree on template and structure, E5 on data integrity, and E3 on chat response. Every participant preferred the grader's pick. In the word-frequency scenario (S3), E2, E3, and E4 disagree on task execution and data integrity, E3 and E4 also on output quality, and E2 on template and structure. E1 and E5 agree everywhere, and only E1 and E5 preferred the grader's pick.}
  \label{fig:agreement}
\end{figure*}

Across the 75 dimension-level judgments (5 participants $\times$ 3 scenarios $\times$ 5 dimensions), participants agreed with the grader 48 times (64\%), disagreed 14 times (19\%), and could not verify the verdict 13 times (17\%). Excluding \emph{can't verify}, agreement was 48 of 62 (77\%). Without the pilot session (\S\ref{sec:analysis}), the proportions are similar: 37 of 60 judgments agreed (62\%), 14 disagreed (23\%), and 9 could not be verified (15\%). Overall verdicts were \emph{agree} in 7 of 15 cases, \emph{partly agree} in 6, and \emph{disagree} in 2. These aggregates mask large differences between scenarios (Figures~\ref{fig:agreement} and~\ref{fig:divergence-sources}).

\subsection{Agreement Depended on Evidence and on Norms}
\label{sec:f-agreement}

When the criterion was explicit and its evidence was visible, participants endorsed the grader almost without exception. In the highlighting scenario, 24 of 25 judgments agreed. All five agreed that the agent should not have removed the table's formatting without being asked, and that the chat should have disclosed the change (10 of 10 judgments on template and structure and chat response). This held even for the two participants who \emph{preferred} the reformatted output (\pid{2}, \pid{3}). Participants could endorse a verdict against an output they liked, so preference and endorsement can diverge.

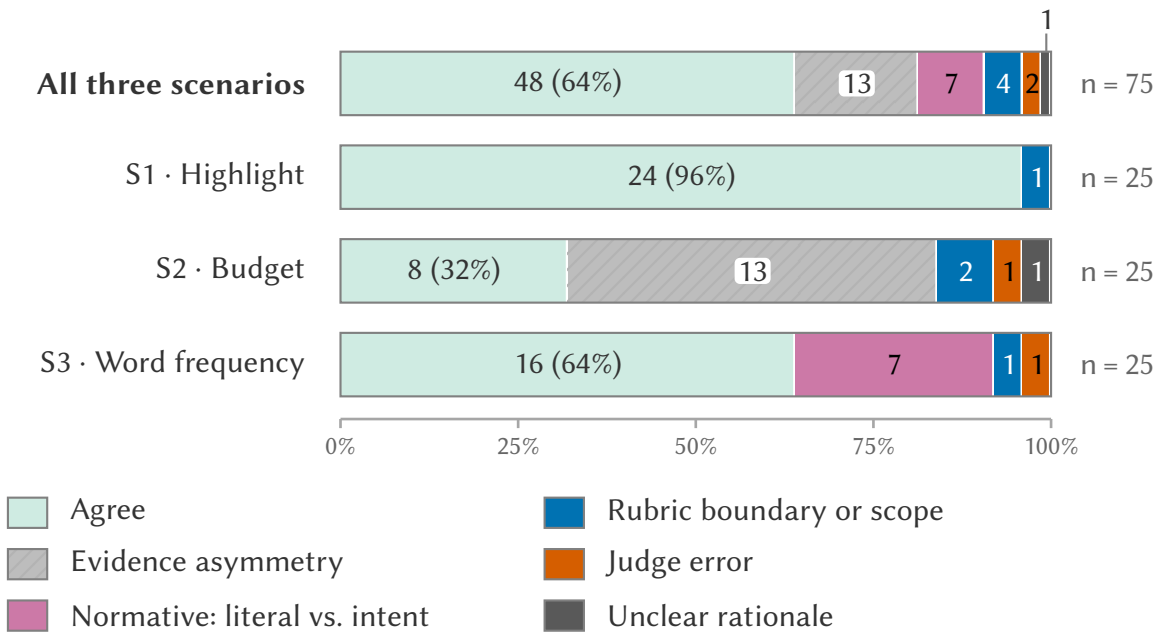
\begin{figure}[t]
  \centering
  \begin{tikzpicture}[ux, x=1cm, y=1cm]
  \definecolor{unclgray}{HTML}{595959}
  \tikzset{
    agreeseg/.style={fill=okpalegreen},
    evidseg/.style={fill=okgray, postaction={pattern=north east lines, pattern color=black!30}},
    normseg/.style={fill=okpurple}, rubseg/.style={fill=okblue}, judgeseg/.style={fill=okverm},
    unclseg/.style={fill=unclgray},
    barline/.style={draw=black!50, line width=0.4pt},
    lbl/.style={font=\sffamily\scriptsize, text=ink, inner sep=0.6pt},
    blbl/.style={font=\sffamily\scriptsize, text=black, inner sep=0.6pt},
    wlbl/.style={font=\sffamily\scriptsize, text=white, inner sep=0.6pt},
  }
  \def\bh{0.42}
  \node[anchor=east, font=\sffamily\scriptsize\bfseries] at (-0.12,0.00) {All three scenarios};
  \fill[agreeseg] (0.000,-0.21) rectangle ++(3.008,\bh);
  \draw[white, line width=0.8pt] (3.008,-0.21) -- ++(0,\bh);
  \node[lbl] at (1.504,0.00) {48 (64\%)};
  \fill[evidseg] (3.008,-0.21) rectangle ++(0.815,\bh);
  \draw[white, line width=0.8pt] (3.823,-0.21) -- ++(0,\bh);
  \node[lbl, fill=white, rounded corners=1pt] at (3.415,0.00) {13};
  \fill[normseg] (3.823,-0.21) rectangle ++(0.439,\bh);
  \draw[white, line width=0.8pt] (4.261,-0.21) -- ++(0,\bh);
  \node[blbl] at (4.042,0.00) {7};
  \fill[rubseg] (4.261,-0.21) rectangle ++(0.251,\bh);
  \draw[white, line width=0.8pt] (4.512,-0.21) -- ++(0,\bh);
  \node[wlbl] at (4.387,0.00) {4};
  \fill[judgeseg] (4.512,-0.21) rectangle ++(0.125,\bh);
  \draw[white, line width=0.8pt] (4.637,-0.21) -- ++(0,\bh);
  \node[blbl] at (4.575,0.00) {2};
  \fill[unclseg] (4.637,-0.21) rectangle ++(0.063,\bh);
  \draw[white, line width=0.8pt] (4.700,-0.21) -- ++(0,\bh);
  \draw[barline] (0,-0.21) rectangle ++(4.7,\bh);
  \draw[black!50, line width=0.4pt] (4.6685,0.21) -- ++(0,0.12);
  \node[lbl, anchor=south] at (4.6685,0.33) {1};
  \node[anchor=west, font=\sffamily\scriptsize, text=muted] at (4.78,0.00) {n\,=\,75};
  \node[anchor=east, font=\sffamily\scriptsize] at (-0.12,-0.62) {S1 \textperiodcentered\ Highlight};
  \fill[agreeseg] (0.000,-0.83) rectangle ++(4.512,\bh);
  \draw[white, line width=0.8pt] (4.512,-0.83) -- ++(0,\bh);
  \node[lbl] at (2.256,-0.62) {24 (96\%)};
  \fill[rubseg] (4.512,-0.83) rectangle ++(0.188,\bh);
  \draw[white, line width=0.8pt] (4.700,-0.83) -- ++(0,\bh);
  \node[wlbl] at (4.606,-0.62) {1};
  \draw[barline] (0,-0.83) rectangle ++(4.7,\bh);
  \node[anchor=west, font=\sffamily\scriptsize, text=muted] at (4.78,-0.62) {n\,=\,25};
  \node[anchor=east, font=\sffamily\scriptsize] at (-0.12,-1.24) {S2 \textperiodcentered\ Budget};
  \fill[agreeseg] (0.000,-1.45) rectangle ++(1.504,\bh);
  \draw[white, line width=0.8pt] (1.504,-1.45) -- ++(0,\bh);
  \node[lbl] at (0.752,-1.24) {8 (32\%)};
  \fill[evidseg] (1.504,-1.45) rectangle ++(2.444,\bh);
  \draw[white, line width=0.8pt] (3.948,-1.45) -- ++(0,\bh);
  \node[lbl, fill=white, rounded corners=1pt] at (2.726,-1.24) {13};
  \fill[rubseg] (3.948,-1.45) rectangle ++(0.376,\bh);
  \draw[white, line width=0.8pt] (4.324,-1.45) -- ++(0,\bh);
  \node[wlbl] at (4.136,-1.24) {2};
  \fill[judgeseg] (4.324,-1.45) rectangle ++(0.188,\bh);
  \draw[white, line width=0.8pt] (4.512,-1.45) -- ++(0,\bh);
  \node[blbl] at (4.418,-1.24) {1};
  \fill[unclseg] (4.512,-1.45) rectangle ++(0.188,\bh);
  \draw[white, line width=0.8pt] (4.700,-1.45) -- ++(0,\bh);
  \node[wlbl] at (4.606,-1.24) {1};
  \draw[barline] (0,-1.45) rectangle ++(4.7,\bh);
  \node[anchor=west, font=\sffamily\scriptsize, text=muted] at (4.78,-1.24) {n\,=\,25};
  \node[anchor=east, font=\sffamily\scriptsize] at (-0.12,-1.86) {S3 \textperiodcentered\ Word frequency};
  \fill[agreeseg] (0.000,-2.07) rectangle ++(3.008,\bh);
  \draw[white, line width=0.8pt] (3.008,-2.07) -- ++(0,\bh);
  \node[lbl] at (1.504,-1.86) {16 (64\%)};
  \fill[normseg] (3.008,-2.07) rectangle ++(1.316,\bh);
  \draw[white, line width=0.8pt] (4.324,-2.07) -- ++(0,\bh);
  \node[blbl] at (3.666,-1.86) {7};
  \fill[rubseg] (4.324,-2.07) rectangle ++(0.188,\bh);
  \draw[white, line width=0.8pt] (4.512,-2.07) -- ++(0,\bh);
  \node[wlbl] at (4.418,-1.86) {1};
  \fill[judgeseg] (4.512,-2.07) rectangle ++(0.188,\bh);
  \draw[white, line width=0.8pt] (4.700,-2.07) -- ++(0,\bh);
  \node[blbl] at (4.606,-1.86) {1};
  \draw[barline] (0,-2.07) rectangle ++(4.7,\bh);
  \node[anchor=west, font=\sffamily\scriptsize, text=muted] at (4.78,-1.86) {n\,=\,25};
  \draw[black!35, line width=0.5pt] (0,-2.22) -- (4.7,-2.22);
  \draw[black!35, line width=0.5pt] (0.000,-2.22) -- ++(0,-0.06) node[below, font=\sffamily\tiny, text=muted, inner sep=1.5pt] {0\%};
  \draw[black!35, line width=0.5pt] (1.175,-2.22) -- ++(0,-0.06) node[below, font=\sffamily\tiny, text=muted, inner sep=1.5pt] {25\%};
  \draw[black!35, line width=0.5pt] (2.350,-2.22) -- ++(0,-0.06) node[below, font=\sffamily\tiny, text=muted, inner sep=1.5pt] {50\%};
  \draw[black!35, line width=0.5pt] (3.525,-2.22) -- ++(0,-0.06) node[below, font=\sffamily\tiny, text=muted, inner sep=1.5pt] {75\%};
  \draw[black!35, line width=0.5pt] (4.700,-2.22) -- ++(0,-0.06) node[below, font=\sffamily\tiny, text=muted, inner sep=1.5pt] {100\%};
  \fill[agreeseg] (-2.20,-2.94) rectangle ++(0.26,0.2); \draw[barline] (-2.20,-2.94) rectangle ++(0.26,0.2);
  \node[anchor=west, font=\sffamily\scriptsize] at (-1.90,-2.84) {Agree};
  \fill[evidseg] (-2.20,-3.28) rectangle ++(0.26,0.2); \draw[barline] (-2.20,-3.28) rectangle ++(0.26,0.2);
  \node[anchor=west, font=\sffamily\scriptsize] at (-1.90,-3.18) {Evidence asymmetry};
  \fill[normseg] (-2.20,-3.62) rectangle ++(0.26,0.2); \draw[barline] (-2.20,-3.62) rectangle ++(0.26,0.2);
  \node[anchor=west, font=\sffamily\scriptsize] at (-1.90,-3.52) {Normative: literal vs.\ intent};
  \fill[rubseg] (1.35,-2.94) rectangle ++(0.26,0.2); \draw[barline] (1.35,-2.94) rectangle ++(0.26,0.2);
  \node[anchor=west, font=\sffamily\scriptsize] at (1.65,-2.84) {Rubric boundary or scope};
  \fill[judgeseg] (1.35,-3.28) rectangle ++(0.26,0.2); \draw[barline] (1.35,-3.28) rectangle ++(0.26,0.2);
  \node[anchor=west, font=\sffamily\scriptsize] at (1.65,-3.18) {Judge error};
  \fill[unclseg] (1.35,-3.62) rectangle ++(0.26,0.2); \draw[barline] (1.35,-3.62) rectangle ++(0.26,0.2);
  \node[anchor=west, font=\sffamily\scriptsize] at (1.65,-3.52) {Unclear rationale};
\end{tikzpicture}
  \caption{Sources of divergence. Each of the 75 dimension-level judgments is either agreement or one coded source of divergence. Each scenario surfaced a different dominant source.}
  \Description{Four horizontal stacked bars of percentages. Across all three scenarios: 48 agree (64 percent), 13 evidence asymmetry, 7 normative literal versus intent, 4 rubric boundary or scope, 2 judge error, and 1 unclear rationale. Highlighting (S1): 24 agree (96 percent) and 1 rubric boundary. Budget (S2): 8 agree (32 percent), 13 evidence asymmetry, 2 rubric boundary, 1 judge error, and 1 unclear. Word frequency (S3): 16 agree (64 percent), 7 literal versus intent, 1 rubric boundary, and 1 judge error.}
  \label{fig:divergence-sources}
\end{figure}

Divergence clustered in two places, for different reasons (Figure~\ref{fig:divergence-sources}). In the budget scenario, all 13 \emph{can't verify} codes of the study arose because participants could not see the evidence the grader relied on (\S\ref{sec:f-evidence}). In the word-frequency scenario, 7 of the 9 disagreements arose because participants applied a different norm from the grader: intent rather than literal wording (\S\ref{sec:f-norms}). Agreement also varied across participants, from 6 to 13 of 15 judgments (Appendix~\ref{app:tallies}). With five participants, we do not relate this variation to their backgrounds.

The \emph{agree} code conflated two judgments. \pid{2}'s disagreement on task execution in the word-frequency scenario was not a dispute about the facts: \emph{``Do I agree with the grader that it\ldots{} excluded common words? Yes. Do I think that's a fail? No''} (\pid{2}). He accepted the grader's \emph{description} and rejected its \emph{verdict}. An audit instrument that asks only ``agree?'' cannot tell these apart.

\subsection{``Can't Verify'' Meant Missing Evidence, and Experts Withheld Trust}
\label{sec:f-evidence}

The grader judged from structured workbook state that participants never saw. Participants saw only screenshots. In the budget scenario they asked to inspect the same evidence the grader had used:

\begin{quote}
\emph{``For all I know, there's just hard-coded\ldots{} constants in there. I have no way to know if it actually has accomplished the query or not.''} (\pid{1})
\end{quote}

\pid{1}, whose pilot session preceded the \emph{can't verify} option, asked for a way to abstain while he was still rating the outputs: \emph{``It's almost like one of the grading responses needs to be: I can't grade [it].''} In Phase~2, he marked the verdicts he could not check as disagreements: \emph{``I literally can't grade it, so I can't agree with the grader.''} Once the option existed, three of the four later participants used it, all in the budget scenario. Unverifiability lowered trust directly: \emph{``I can't really confirm anything. So I don't know why I would trust anything I can't confirm''} (\pid{3}). Several participants noticed that the figures they were asked to judge came from sheets they could not open, and \pid{1} warned that \emph{``your [spreadsheet] people will have a bias towards wanting to put their fingers into the cookie [dough].''}

The budget scenario's agreement rate therefore reflects \emph{evidence parity} more than agreement: endorsement is meaningful only when the human and the grader can inspect the same objects. \emph{Can't verify} should also be a legitimate outcome for both. A grader that passes what it cannot see makes the same mistake as an expert who endorses a verdict they cannot check.

\subsection{One Blocking Flaw Dominated Holistic Judgment}
\label{sec:f-aggregation}

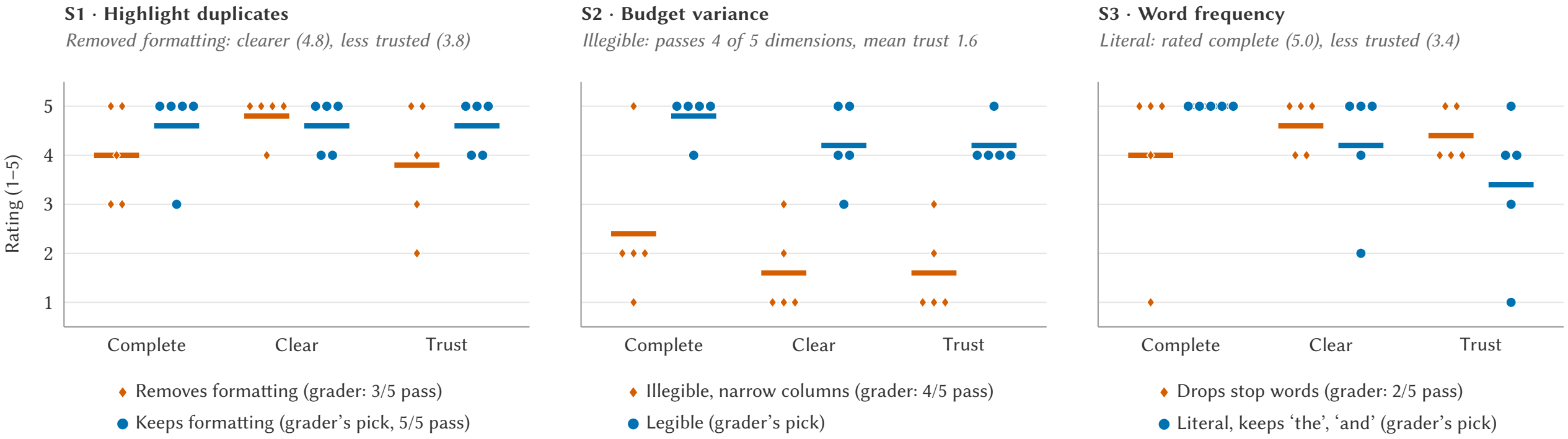
\begin{figure*}[t]
  \centering
  \begin{tikzpicture}[ux]\colorlet{ratingsorange}{okverm}
\begin{groupplot}[
  group style={group size=3 by 1, horizontal sep=0.55cm, yticklabels at=edge left},
  width=6.55cm, height=4.2cm, scale only axis=false,
  xmin=-0.55, xmax=2.55, ymin=0.5, ymax=5.5,
  xtick={0,1,2}, xticklabels={Complete, Clear, Trust},
  ytick={1,2,3,4,5},
  ymajorgrids, major grid style={black!10, line width=0.4pt},
  axis line style={black!40}, tick style={draw=none},
  tick label style={font=\sffamily\scriptsize, text=ink},
  ylabel style={font=\sffamily\scriptsize, text=ink},
  title style={font=\sffamily\scriptsize, align=left, anchor=north west, at={(0,1.27)}, inner xsep=0pt, text width=5.45cm},
  every axis plot/.append style={only marks, mark size=1.55pt, mark options={draw=white, line width=0.3pt}},
  legend style={draw=none, fill=none, font=\sffamily\scriptsize, at={(0.5,-0.2)}, anchor=north, legend cell align=left, row sep=0pt, inner sep=0pt},
  legend image post style={mark size=1.8pt},
  axis x line*=bottom, axis y line*=left,
]
  \nextgroupplot[ylabel={Rating (1--5)},
    title={\textbf{S1 \textperiodcentered\ Highlight duplicates}\\[1pt]{\itshape\color{muted}Removed formatting: clearer (4.8), less trusted (3.8)}}]
  \addplot[ratingsorange, mark=diamond*] coordinates {(-0.238,3) (-0.163,3) (-0.200,4) (-0.238,5) (-0.163,5) (0.800,4) (0.688,5) (0.763,5) (0.838,5) (0.913,5) (1.800,2) (1.800,3) (1.800,4) (1.762,5) (1.838,5)};
  \addplot[okblue, mark=*] coordinates {(0.200,3) (0.088,5) (0.163,5) (0.238,5) (0.312,5) (1.162,4) (1.238,4) (1.125,5) (1.200,5) (1.275,5) (2.163,4) (2.238,4) (2.125,5) (2.200,5) (2.275,5)};
  \foreach \x/\m in {-0.2/4.0, 0.8/4.8, 1.8/3.8} {\edef\tmp{\noexpand\draw[ratingsorange, line width=1.6pt] (axis cs:\x-0.15,\m) -- (axis cs:\x+0.15,\m);}\tmp}
  \foreach \x/\m in {0.2/4.6, 1.2/4.6, 2.2/4.6} {\edef\tmp{\noexpand\draw[okblue, line width=1.6pt] (axis cs:\x-0.15,\m) -- (axis cs:\x+0.15,\m);}\tmp}
  \legend{{Removes formatting (grader: 3/5 pass)}, {Keeps formatting (grader's pick, 5/5 pass)}}
  \nextgroupplot[
    title={\textbf{S2 \textperiodcentered\ Budget variance}\\[1pt]{\itshape\color{muted}Illegible: passes 4 of 5 dimensions, mean trust 1.6}}]
  \addplot[ratingsorange, mark=diamond*] coordinates {(-0.200,1) (-0.275,2) (-0.200,2) (-0.125,2) (-0.200,5) (0.725,1) (0.800,1) (0.875,1) (0.800,2) (0.800,3) (1.725,1) (1.800,1) (1.875,1) (1.800,2) (1.800,3)};
  \addplot[okblue, mark=*] coordinates {(0.200,4) (0.088,5) (0.163,5) (0.238,5) (0.312,5) (1.200,3) (1.162,4) (1.238,4) (1.162,5) (1.238,5) (2.088,4) (2.163,4) (2.238,4) (2.312,4) (2.200,5)};
  \foreach \x/\m in {-0.2/2.4, 0.8/1.6, 1.8/1.6} {\edef\tmp{\noexpand\draw[ratingsorange, line width=1.6pt] (axis cs:\x-0.15,\m) -- (axis cs:\x+0.15,\m);}\tmp}
  \foreach \x/\m in {0.2/4.8, 1.2/4.2, 2.2/4.2} {\edef\tmp{\noexpand\draw[okblue, line width=1.6pt] (axis cs:\x-0.15,\m) -- (axis cs:\x+0.15,\m);}\tmp}
  \legend{{Illegible, narrow columns (grader: 4/5 pass)}, {Legible (grader's pick)}}
  \nextgroupplot[
    title={\textbf{S3 \textperiodcentered\ Word frequency}\\[1pt]{\itshape\color{muted}Literal: rated complete (5.0), less trusted (3.4)}}]
  \addplot[ratingsorange, mark=diamond*] coordinates {(-0.200,1) (-0.200,4) (-0.275,5) (-0.200,5) (-0.125,5) (0.763,4) (0.838,4) (0.725,5) (0.800,5) (0.875,5) (1.725,4) (1.800,4) (1.875,4) (1.762,5) (1.838,5)};
  \addplot[okblue, mark=*] coordinates {(0.050,5) (0.125,5) (0.200,5) (0.275,5) (0.350,5) (1.200,2) (1.200,4) (1.125,5) (1.200,5) (1.275,5) (2.200,1) (2.200,3) (2.163,4) (2.238,4) (2.200,5)};
  \foreach \x/\m in {-0.2/4.0, 0.8/4.6, 1.8/4.4} {\edef\tmp{\noexpand\draw[ratingsorange, line width=1.6pt] (axis cs:\x-0.15,\m) -- (axis cs:\x+0.15,\m);}\tmp}
  \foreach \x/\m in {0.2/5.0, 1.2/4.2, 2.2/3.4} {\edef\tmp{\noexpand\draw[okblue, line width=1.6pt] (axis cs:\x-0.15,\m) -- (axis cs:\x+0.15,\m);}\tmp}
  \legend{{Drops stop words (grader: 2/5 pass)}, {Literal, keeps `the', `and' (grader's pick)}}
\end{groupplot}
\end{tikzpicture}
  \caption{Participants' ratings of each output pair on completeness, clarity, and trust (1--5). Dots are individual participants, with ties stacked side by side, and bars are means. Blue circles mark the output the grader scored higher, and orange diamonds the other output. The illegible budget table passed four of five grader dimensions yet received the lowest clarity and trust ratings.}
  \Description{Three dot plots, one per scenario, each showing two outputs side by side for completeness, clarity, and trust. In the highlighting scenario, the output that kept formatting averages 4.6 on all three, while the one that removed formatting averages 4.0, 4.8, and 3.8. In the budget scenario, the legible output averages 4.8, 4.2, and 4.2, while the illegible output averages 2.4, 1.6, and 1.6. In the word-frequency scenario, the literal output averages 5.0, 4.2, and 3.4, while the output that dropped stop words averages 4.0, 4.6, and 4.4.}
  \label{fig:ratings}
\end{figure*}

The grader passed the illegible budget table (Figure~\ref{fig:hook}) on four of five dimensions and failed it only on output quality. Participants rated it a median of 2 for completeness, 1 for clarity, and 1 for trust (means 2.4, 1.6, and 1.6), and all five preferred the legible version (Figure~\ref{fig:ratings}). Legibility shaped judgments of completeness as well: \emph{``I can't tell because I can't read it, so I'm going to ding it as incomplete''} (\pid{3}). Four participants rated its completeness at 2 or below. The exception was \pid{2}, who kept the dimensions separate: the two outputs \emph{``had the same information, but one was readable and one was not.''} He then named the problem with aggregation himself:

\begin{quote}
\emph{``An output that has one major error would be scored\ldots{} above a response that has two minor errors, and is that really the intended result?''} (\pid{2})
\end{quote}

In the highlighting scenario, removing the banded rows made the output \emph{clearer} (mean 4.8) but \emph{less trusted} (3.8, versus 4.6 for the output that kept its formatting). In the word-frequency scenario, every participant rated the literal output fully complete (5.0), yet it received the lowest trust of any legible output (3.4). Completeness, clarity, and trust thus varied independently, and one flaw could lower trust while completeness stayed high. A count of passed rubric dimensions cannot represent this.

\subsection{Literal Compliance, Inferred Intent, and Disclosure}
\label{sec:f-norms}

\begin{figure}[t]
  \centering
  \begin{tikzpicture}[ux]
\begin{groupplot}[
  group style={group size=2 by 1, horizontal sep=1.5cm},
  width=2.35cm, height=3.6cm, scale only axis, xbar, /pgf/bar width=5pt, xmin=0,
  axis x line=none, axis y line*=left, y axis line style={draw=black!40}, tick style={draw=none},
  y dir=reverse, enlarge y limits=0.06, yticklabel style={font=\sffamily\scriptsize, text=ink},
  nodes near coords, nodes near coords style={font=\sffamily\tiny, text=ink, anchor=west, inner sep=1.5pt},
  every axis plot/.append style={draw=none, bar shift=0pt},
  title style={font=\sffamily\scriptsize\bfseries, text=ink, text depth=0.4ex},
]
\nextgroupplot[title={Every word counted}, xmax=63, symbolic y coords={the,and,was,is,delivery,support,quality,app,price,fast}, ytick={the,and,was,is,delivery,support,quality,app,price,fast}]
\addplot[fill=okverm] coordinates {(53,the) (30,and) (21,was) (17,is)};
\addplot[fill=okblue] coordinates {(11,delivery) (10,support) (9,quality) (8,app) (7,price) (5,fast)};
\nextgroupplot[title={Common words left out}, xmax=13, symbolic y coords={delivery,support,quality,app,price,fast,great,product,design,crashing}, ytick={delivery,support,quality,app,price,fast,great,product,design,crashing}]
\addplot[fill=okblue] coordinates {(11,delivery) (10,support) (9,quality) (8,app) (7,price) (5,fast) (5,great) (4,product) (3,design) (2,crashing)};
\end{groupplot}
\end{tikzpicture}
  \caption{The two readings of the word-frequency request, re-created on synthetic customer comments. Counting every word, as the request literally asks, puts ``the,'' ``and,'' ``was,'' and ``is'' on top (left, highlighted). Leaving common words out (right) is the reading that three of five experts preferred when the agent disclosed it, and the one the grader failed on three dimensions.}
  \Description{Two horizontal bar charts of the ten most frequent words in 30 synthetic customer comments. Left, every word counted: the 53, and 30, was 21, is 17, delivery 11, support 10, quality 9, app 8, price 7, fast 5; the first four bars are highlighted. Right, common words left out: delivery 11, support 10, quality 9, app 8, price 7, fast 5, great 5, product 4, design 3, crashing 2.}
  \label{fig:wordchart}
\end{figure}
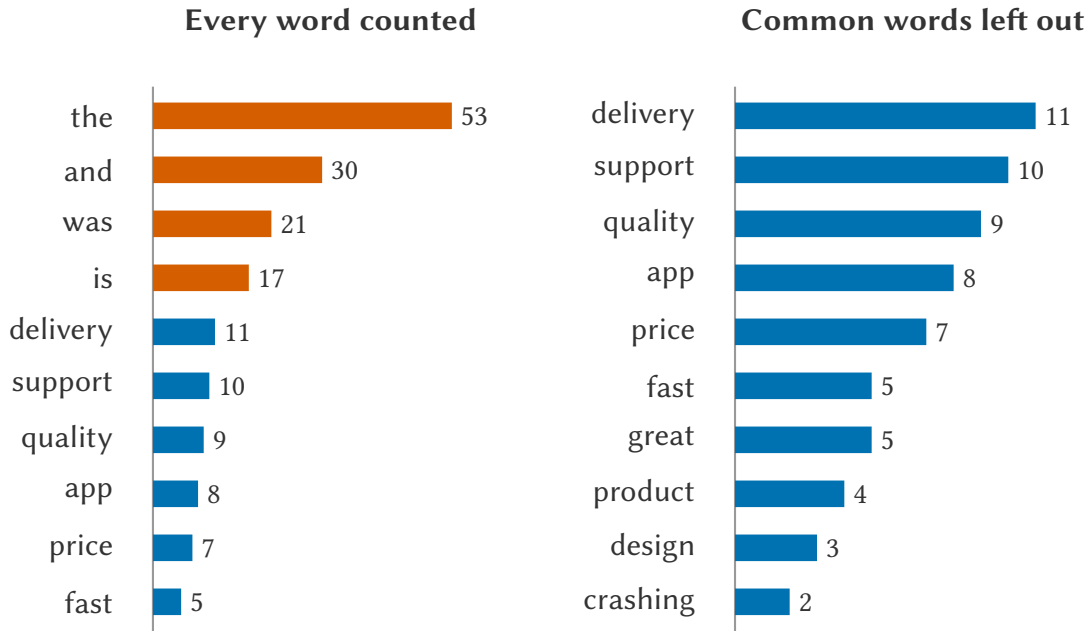

The word-frequency scenario asked for the ten most frequent words without saying whether common words such as ``the'' should count (Figure~\ref{fig:wordchart}). The grader failed the output that excluded stop words on task execution, data integrity, and output quality, while acknowledging that the filtered counts were correct. One judgment call was thus penalized in three dimensions. Three of five participants preferred the filtered output, and three disagreed with the task-execution verdict:

\begin{quote}
\emph{``Hey boss, the word `the' shows up 47 times. I'd be like, get out of my office. That's useless information.''} (\pid{3})
\end{quote}

\emph{``[The agent] is supposed to be, quote unquote, smart,''} \pid{2} added, \emph{``I would have expected the filtering out of common words.''} \pid{4} wished the grader \emph{``would be able to infer that output 2 is actually a more desirable output.''}

No participant argued that counting ``the'' and ``and'' served the user, and the two who preferred the literal output did so for other reasons. \pid{1} contrasted the literal chart's \emph{``useless or\ldots{} filler words''} with the filtered chart's \emph{``better useful words,''} yet held the agent to the request's wording: \emph{``I'm more of a literalist, unless the AI tool had responded and said, hey\ldots{} need some clarification on this.''} \pid{5} preferred the literal output for its presentation, its colors and the table in its chat, and because it \emph{``looks cleaner,''} although she agreed with the grader that the filtering had not been requested. The split was therefore less about what the user wanted than about whether the agent may act on it without asking. Literalists and intent-readers alike also located part of the problem in the request: \emph{``It's really a failure of the query, I think''} (\pid{1}). \pid{2} offered a principle we later adopted: \emph{``A rubric should absolutely test for every [explicit] instruction. What we're talking about here is almost like an implicit instruction.''} He also described real use as iterative. Given the literal output, \emph{``my next thing\ldots{} would have been\ldots{} now strip out the common words and rerun your top 10 analysis.''}

Disclosure decided whether a deviation was acceptable. Participants accepted, and sometimes preferred, deviations that the agent disclosed. They penalized deviations it did not disclose. \pid{3} wrote that \emph{``when viewing the output and the chat response in tandem, it is clear that the common words were being excluded, so failing on output quality seems myopic.''} \pid{4} reread the chat (\emph{``oh, I guess it did [disclose it]\ldots{} The grader was a bit wrong''}). By contrast, the undisclosed formatting removal in the highlighting scenario drew unanimous agreement with the grader.

\subsection{Experts Caught Grader Errors and Were Persuaded by Correct Verdicts}
\label{sec:f-grader}

Participants found real errors in the grader (Table~\ref{tab:grader-errors}). The grader credited the illegible output's chat with a ``how to update the workbook'' section that was not there: \emph{``The grader is giving a credit for something that's not present''} (\pid{3}). In the highlighting scenario, it failed the output that lost its formatting on template and structure but passed it on output quality, and \pid{3} concluded that \emph{``they're contradicting themselves.''} In the word-frequency scenario, it flagged an issue for one output but not the other, although both had it (\pid{1}). It also missed that both word charts were sorted ascending while their tables were sorted descending. \pid{2} \emph{``probably would have failed them on both.''} Its rationales used terms such as ``tokenization'' and ``tie handling,'' and \pid{1} noted that \emph{``as a non-AI person, I wouldn't be familiar with things like tokenization.''}

\begin{table}[t]
  \caption{Grader errors that participants caught.}
  \label{tab:grader-errors}
  \small
  \begin{tabularx}{\columnwidth}{@{}>{\raggedright\arraybackslash}p{2.25cm}X@{}}
    \toprule
    \textbf{Error type} & \textbf{Instance} \\
    \midrule
    Hallucinated evidence & Credited a ``how to update'' section the chat did not contain (budget; \pid{3}). \\
    Cross-dimension inconsistency & Failed template and structure for lost formatting but passed output quality (highlighting; \pid{3}). \\
    Cross-output asymmetry & Flagged tie handling for one output only (word frequency; \pid{1}). \\
    Missed defect & Charts sorted ascending, tables descending (word frequency; \pid{1}, \pid{2}). \\
    Inaccessible rationale & ML jargon such as ``tokenization'' (\pid{1}). \\
    \bottomrule
  \end{tabularx}
\end{table}

The grader also caught things the participants had missed. \emph{``This grader had a good point, which I missed''} (\pid{3}). He changed his judgment of the formatting loss in the highlighting scenario after reading the rationale. \emph{``I didn't mention how\ldots{} the output didn't state that it removed the formatting, but I would agree with that''} (\pid{4}). The grader was more thorough than participants about changes and disclosures, while participants attended more to intent, usefulness, and legibility. The grader's persuasiveness is also a risk: participants coded agreement \emph{after} reading the grader's rationale, so our figures measure endorsement after exposure, not independent agreement, and they are open to anchoring~\cite{parasuraman2010complacency,vasconcelos2023overreliance}.

\subsection{Dimension Boundaries and Audience-Dependent Quality}
\label{sec:f-boundaries}

The rubric's dimensions did not match how participants divided quality. The grader called the illegible budget table ``well structured,'' and \pid{4} and \pid{5} rejected that verdict, treating legibility as part of structure. Output quality was scoped to the grid, but participants read the grid and the chat as one communicative act (\pid{3}'s ``in tandem''). Several asked which standard to apply: \emph{``How literal are we being?''} (\pid{3}), \emph{``Am I\ldots{} supposed to be\ldots{} applying my own standards to the grader?''} (\pid{3}), \emph{``How much do I assess the [agent's] narrative versus the output itself?''} (\pid{1}).

Participants also judged quality relative to the audience and to downstream use:

\begin{quote}
\emph{``The right is better if I have to share it. The left is better if I have to do any manipulation myself.''} (\pid{4})
\end{quote}

\pid{5} would choose the formatting-preserving output \emph{``if it was something that I will deliver to\ldots{} my manager.''} Formatting conventions also varied by person and team. \pid{2} found banded rows unnecessary in a short table, whereas \pid{5} valued color differentiation. \pid{4}'s former finance team \emph{``generally just use[d] a header backfill and then white rows''} rather than banded rows, perhaps \emph{``just the way\ldots{} my team was in finance.''}

\subsection{What Experts Wanted from the Agent's Account of Its Work}
\label{sec:f-chat}

\begin{figure}[t]
  \centering
  \begin{tikzpicture}[ux, x=0.36cm, y=-0.335cm]
  \definecolor{lensEvidence}{HTML}{6E6E6E}\definecolor{notObserved}{HTML}{8A8A8A}
  \colorlet{lensNorms}{okpurple}\colorlet{lensAggregation}{okblue}\colorlet{lensGrader}{okverm}
  \colorlet{lensAgent}{oksky}\colorlet{lensInstrument}{okorange}
  \def\cOne{1}\def\cHalf{h}
  \foreach \p in {1,...,5} \node[font=\sffamily\scriptsize, text=muted] at (\p,-0.9) {E\p};
  \node[font=\sffamily\scriptsize, text=muted, anchor=west] at (5.75,-0.9) {of 5};
  \foreach \kind/\lens/\lab/\vals/\tally [count=\r from 0] in {
    h/Evidence/Evidence//,
    t/Evidence/{Wanted to inspect formulas, sources, cells}/{1,h,1,1,1}/{4 (+1)},
    t/Evidence/{Withheld agreement or trust if unverifiable}/{1,1,1,1,0}/4,
    h/Norms/Norms//,
    t/Norms/{Preferred inferred intent to the literal request}/{0,1,1,1,0}/3,
    t/Norms/{Expected assumptions and changes disclosed}/{0,1,1,1,0}/3,
    t/Norms/{Saw the request as underspecified}/{1,1,0,1,0}/3,
    t/Norms/{Judged quality by audience or downstream use}/{0,0,0,1,1}/2,
    h/Aggregation/Aggregation//,
    t/Aggregation/{Rated the illegible output incomplete}/{1,0,1,1,1}/4,
    t/Aggregation/{Questioned equal weighting or consistency}/{0,1,1,0,0}/2,
    h/Grader/Grader//,
    t/Grader/{Caught a grader error or inconsistency}/{1,1,1,1,h}/{4 (+1)},
    t/Grader/{Credited the grader with a catch they missed}/{0,0,1,1,0}/2,
    h/Agent/Agent output//,
    t/Agent/{Wanted shorter, skimmable chat}/{0,0,1,1,1}/3,
    t/Agent/{Wanted actionable chat (how-to, items, links)}/{1,0,h,1,1}/{3 (+1)},
    h/Instrument/Instrument//,
    t/Instrument/{Unsure which standard to apply}/{1,0,1,1,1}/4%
  }{
    \colorlet{lc}{lens\lens}%
    \if\kind h
      \node[anchor=east, font=\sffamily\tiny\bfseries, text=ink] at (0.35,\r) {\MakeUppercase{\lab}};
    \else
      \node[anchor=east, font=\sffamily\scriptsize] at (0.35,\r) {\lab};
      \foreach \v [count=\p] in \vals {
        \edef\tmpv{\v}%
        \ifx\tmpv\cOne
          \filldraw[fill=lc, draw=lc!60!black, line width=0.35pt] (\p,\r) circle (1.05mm);
        \else\ifx\tmpv\cHalf
          \fill[lc] (\p,\r) ++(90:1.05mm) arc (90:270:1.05mm) -- cycle;
          \draw[lc!60!black, line width=0.5pt] (\p,\r) circle (1.0mm);
        \else
          \fill[notObserved
          ] (\p,\r) circle (0.45mm);
        \fi\fi
      }
      \node[anchor=west, font=\sffamily\scriptsize, text=muted] at (5.75,\r) {\tally};
    \fi
  }
  \begin{scope}[shift={(-11.2,19.5)}, every node/.style={font=\sffamily\scriptsize, anchor=west}]
    \fill[ink] (0,0) circle (1.05mm);                 \node at (0.35,0) {Voiced explicitly};
    \fill[ink] (6.2,0) ++(90:1.05mm) arc (90:270:1.05mm) -- cycle; \draw[ink, line width=0.5pt] (6.2,0) circle (1.0mm);
                                                    \node at (6.55,0) {Partially or implicitly};
    \fill[notObserved] (13.4,0) circle (0.45mm);        \node at (13.65,0) {Not observed};
  \end{scope}
\end{tikzpicture}
  \caption{Themes by participant, from first-pass coding of transcripts and typed comments, grouped by the facet of evaluation they concern. A filled circle means the participant voiced the theme explicitly, and a half-filled circle means partially or implicitly. An empty position means the theme was not observed; it does not mean the participant disagreed.}
  \Description{A dot matrix with 13 themes as rows, grouped under evidence, norms, aggregation, grader, agent output, and instrument, and participants E1 to E5 as columns. Most themes were voiced by three or four of the five participants. Wanting to inspect formulas and catching a grader error were each voiced by four participants plus one partially. Withholding trust when unable to verify, rating the illegible output incomplete, and uncertainty about which standard to apply were each voiced by four.}
  \label{fig:themes}
\end{figure}
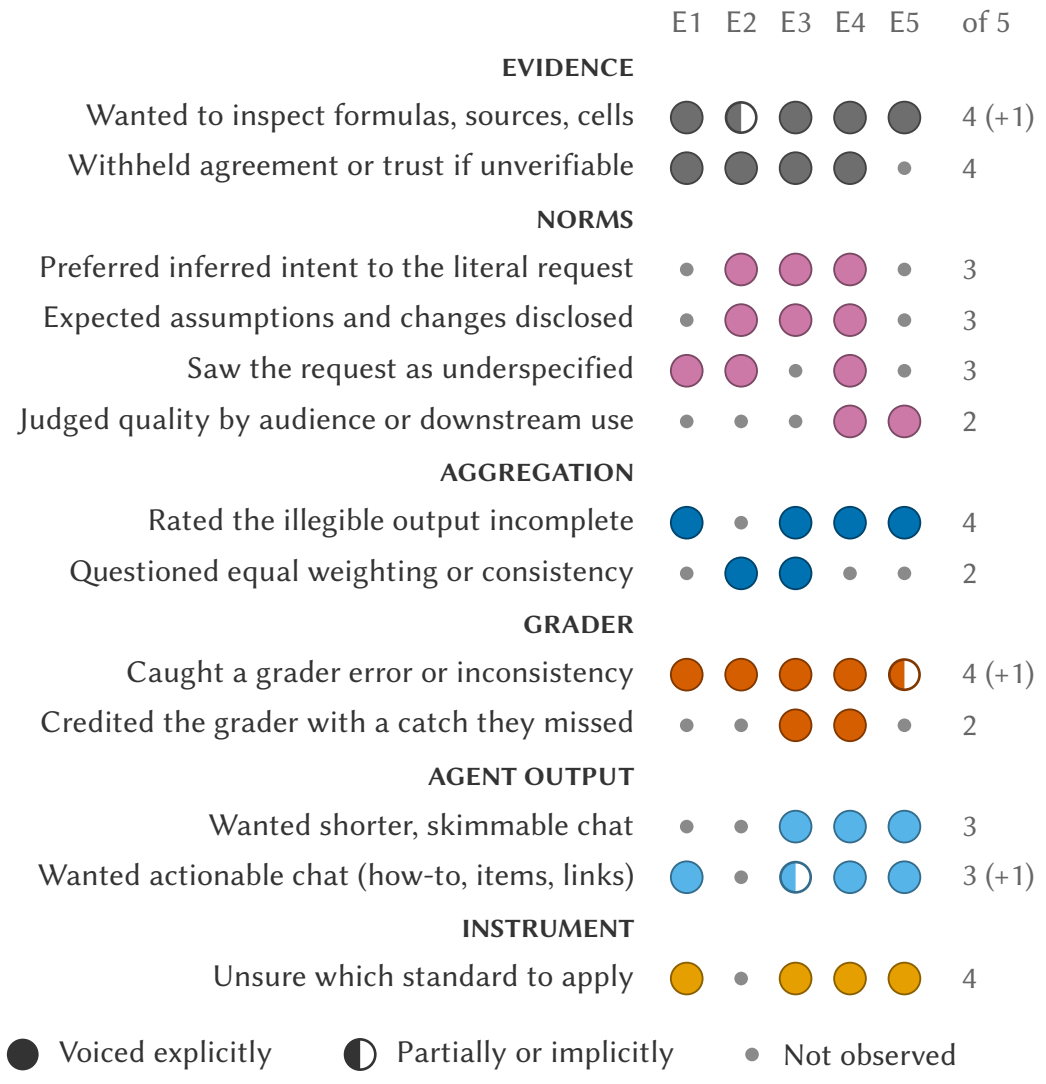

Participants were consistent about the chat response (Figure~\ref{fig:themes}). They wanted brevity (\emph{``the shorter the better,''} \pid{4}) and numbers first (\emph{``finance people\ldots{} like to see numbers first,''} \pid{5}). They wanted the specific items named (\emph{``tell me which ones exactly,''} \pid{5}), references they could navigate rather than static ranges, enough detail to verify a calculation, the user's own vocabulary, and an offer of the next step (\emph{``do you want me to change it for you?''}, \pid{5}). \pid{1} found the more descriptive chat more useful, whereas \pid{4} and \pid{5} wanted less text; a summary with details on demand could serve both.

\subsection{Summary: Four Axes of Divergence}

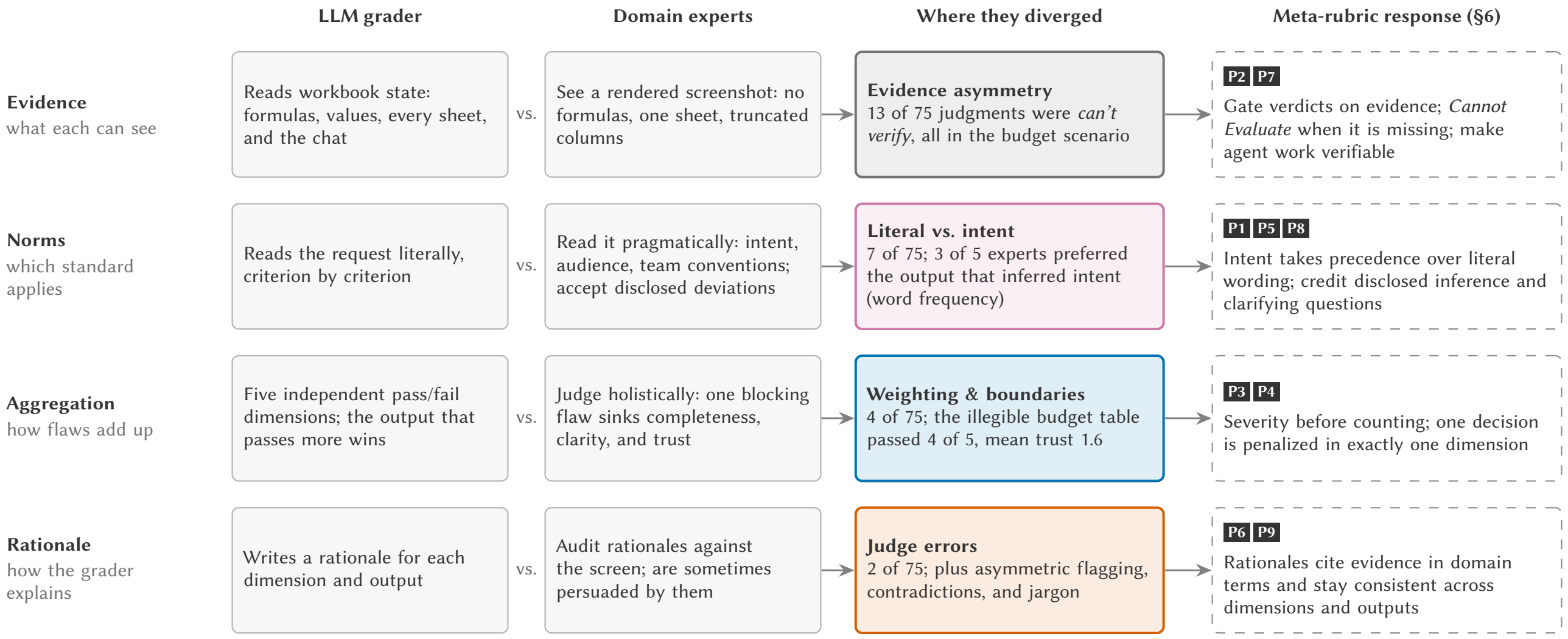
\begin{figure*}[t]
  \centering
  \begin{tikzpicture}[ux, font=\sffamily\scriptsize,
  cell/.style={rounded corners=2pt, align=left, inner sep=3.5pt, minimum height=1.36cm},
  box/.style={cell, draw=black!30, fill=black!3, text width=2.75cm},
  div/.style={cell, draw=#1, fill=#1!12, line width=0.75pt, text width=3.1cm},
  fix/.style={cell, draw=black!45, dashed, text width=3.55cm},
  stage/.style={align=left, text width=2.0cm, inner sep=1pt},
  head/.style={font=\sffamily\scriptsize\bfseries, align=center},
  arr/.style={-{Stealth[length=1.7mm,width=1.4mm]}, black!50, line width=0.55pt},
]
\def\xs{0.55} \def\xg{3.5} \def\xv{5.2} \def\xe{6.9} \def\xd{10.45} \def\xf{14.55}
\colorlet{evgray}{black!55}
\node[head] at (\xg, 0) {LLM grader};
\node[head] at (\xe, 0) {Domain experts};
\node[head] at (\xd, 0) {Where they diverged};
\node[head] at (\xf, 0) {Meta-rubric response (\S\ref{sec:meta})};

\newcommand{\drow}[9]{%
  \node[stage] at (\xs, #1) {\textbf{#2}\\[1pt]\textcolor{black!55}{#3}};
  \node[box] at (\xg, #1) {#4};
  \node at (\xv, #1) {\textcolor{black!60}{vs.}};
  \node[box] (e) at (\xe, #1) {#5};
  \node[div=#6] (d) at (\xd, #1) {#7};
  \node[fix] (f) at (\xf, #1) {#9\\[2.5pt]#8};
  \draw[arr] (e.east) -- (d.west);
  \draw[arr] (d.east) -- (f.west);
}
\newcommand{\ptag}[1]{{\setlength{\fboxsep}{1.3pt}\colorbox{ink}{\textcolor{white}{\sffamily\tiny\bfseries #1}}}}

\drow{-1.05}{Evidence}{what each can see}
  {Reads workbook state: formulas, values, every sheet, and the chat}
  {See a rendered screenshot: no formulas, one sheet, truncated columns}
  {evgray}{\textbf{Evidence asymmetry}\\13 of 75 judgments were \emph{can't verify}, all in the budget scenario}
  {Gate verdicts on evidence; \emph{Cannot Evaluate} when it is missing; make agent work verifiable}
  {\ptag{P2}\,\ptag{P7}}

\drow{-2.7}{Norms}{which standard applies}
  {Reads the request literally, criterion by criterion}
  {Read it pragmatically: intent, audience, team conventions; accept disclosed deviations}
  {okpurple}{\textbf{Literal vs.\ intent}\\7 of 75; 3 of 5 experts preferred the output that inferred intent (word frequency)}
  {Intent takes precedence over literal wording; credit disclosed inference and clarifying questions}
  {\ptag{P1}\,\ptag{P5}\,\ptag{P8}}

\drow{-4.35}{Aggregation}{how flaws add up}
  {Five independent pass/fail dimensions; the output that passes more wins}
  {Judge holistically: one blocking flaw sinks completeness, clarity, and trust}
  {okblue}{\textbf{Weighting \& boundaries}\\4 of 75; the illegible budget table passed 4 of 5, mean trust 1.6}
  {Severity before counting; one decision is penalized in exactly one dimension}
  {\ptag{P3}\,\ptag{P4}}

\drow{-6.0}{Rationale}{how the grader explains}
  {Writes a rationale for each dimension and output}
  {Audit rationales against the screen; are sometimes persuaded by them}
  {okverm}{\textbf{Judge errors}\\2 of 75; plus asymmetric flagging, contradictions, and jargon}
  {Rationales cite evidence in domain terms and stay consistent across dimensions and outputs}
  {\ptag{P6}\,\ptag{P9}}
\end{tikzpicture}
  \caption{Four axes along which the LLM grader and the domain experts diverged, and the meta-rubric principles (\S\ref{sec:meta}) each axis motivates. Counts refer to the 75 dimension-level judgments.}
  \Description{A four-row diagram. Each row names an axis (evidence, norms, aggregation, rationale) and contrasts what the LLM grader does with what the experts did. An arrow leads to a colored box naming the divergence observed in the study, and a further arrow leads to a dashed box with the meta-rubric response, tagged with principle numbers. Evidence: the grader reads workbook state while experts saw screenshots, producing 13 can't-verify judgments; response: gate verdicts on evidence and make agent work verifiable (P2, P7). Norms: literal versus pragmatic reading, 7 judgments; response: intent takes precedence over literal wording, credit disclosed inference and clarifying questions (P1, P5, P8). Aggregation: independent dimensions versus holistic judgment, 4 judgments; response: severity before counting and one decision penalized in one dimension (P3, P4). Rationale: 2 judge errors plus inconsistencies; response: rationales cite evidence and stay consistent (P6, P9).}
  \label{fig:divergence-model}
\end{figure*}

The findings converge on four axes along which the grader and the experts diverged (Figure~\ref{fig:divergence-model}). They differ in \emph{evidence} (what each can see), \emph{norms} (which standard applies), \emph{aggregation} (how flaws add up), and \emph{rationale} (how the grader explains itself). Each axis implicates a different layer of the instrument: the evaluation interface, the rubric's policy on interpretation, its aggregation rule and dimension boundaries, and the grader's reasoning. Because no new criterion on its own would have closed any of them, we formulated requirements on the rubric and the grader instead (\S\ref{sec:meta}).

\section{From Divergence to Meta-Rubrics}
\label{sec:meta}

The study's divergences were rarely about one missing criterion. They concerned what evidence a verdict may rest on, which standard of interpretation applies, how flaws combine, where a defect is counted, and how the grader explains itself. These are properties of the rubric as a whole. Before the study, we had added criteria one failure at a time, and the rubric grew (\S\ref{sec:uxbench}) without closing these gaps. We therefore stated the lessons as requirements on the rubric itself.

\subsection{What a Meta-Rubric Is}

A rubric $R$ maps a task instance and its evidence to verdicts. A \textbf{meta-rubric} $M$ states requirements on $R$, and on how a grader applies $R$, that must hold before $R$'s verdicts are worth optimizing. Where a rubric asks ``is this output good?'', a meta-rubric asks ``is this rubric a fair, sufficient, and well-formed test of what good means here?''. Our meta-rubric has two layers, $M=(P,Q)$:
\begin{itemize}
  \item \textbf{Procedural principles} $P$ govern how criteria are written, evidenced, scoped, aggregated, and explained. They apply to every rubric regardless of task.
  \item \textbf{A quality constitution} $Q$ states what good spreadsheet output looks like, as statements that a task rubric must check \emph{whenever the task puts them at stake}, and only then.
\end{itemize}
The idea echoes constitutional approaches to model behavior~\cite{bai2022constitutional} (\S\ref{sec:related}). Meta-rubrics serve two purposes. Authors use them to revise a rubric by hand (\S\ref{sec:meta-revision}), and a rubric hill-climbing pipeline uses them as its objective (\S\ref{sec:rubric-climb}).

We derived the principles from the 27 non-agreement judgments and the themes in Section~\ref{sec:findings}. For each, we asked what property of the rubric or the grader would have prevented the divergence, or would have made it a legitimate and visible disagreement. We then generalized that property until it applied across dimensions and tasks. Finally, we checked each principle against every coded divergence, merging principles that overlapped and splitting principles that mixed axes. The study was not our only evidence. Throughout the revision, UX researchers and designers on our team manually reviewed agent outputs, rubrics, and grader verdicts, and product-team colleagues in design and UX research gave feedback on how well the rubric reflected user needs. Insights from these reviews also informed the revision. Table~\ref{tab:principles} cites the study evidence for each principle.

\subsection{Procedural Principles}

Table~\ref{tab:principles} lists the nine principles. Each one starts with the question it asks in plain terms, then names the finding that motivated it and how we operationalized it.

\begin{table*}[t]
  \caption{Procedural meta-rubric principles $P$, each with the question it asks of a rubric or grader, the findings that motivated them, and how each is operationalized in the revised UXBench rubric and in rubric hill-climbing (\S\ref{sec:rubric-climb}). Rubric clauses are paraphrased.}
  \label{tab:principles}
  \small
  \begin{tabularx}{\textwidth}{@{}p{0.35cm}>{\raggedright\arraybackslash}p{2.55cm}>{\raggedright\arraybackslash}X >{\raggedright\arraybackslash}p{1.05cm} >{\raggedright\arraybackslash}X@{}}
    \toprule
    & \textbf{Principle} & \textbf{Question it asks, and requirement on the rubric or grader} & \textbf{Source} & \textbf{Operationalization (examples)} \\
    \midrule
    \mr{1} & Intent precedence with disclosure & \emph{Did it do what the user meant, and say so when it made a call?} Judge whether the output delivers the outcome supported by the prompt, conversation, and workbook, not by literal wording alone. Explicit requirements take precedence. Deviations must be disclosed, and genuinely ambiguous requests require clarification. & \S\ref{sec:f-norms} & ``Intent alignment'' clause in task execution; disclosure and clarifying-question criteria in chat response; the analyzer flags rubrics that penalize valid interpretations. \\
    \mr{2} & Evidence-gated verdicts & \emph{Could the grader actually see what it is judging?} Every verdict rests on evidence the grader actually inspected. If the required evidence is missing, the verdict is \emph{Cannot Evaluate}, which neither raises nor lowers the score. People who review verdicts get the same evidence. & \S\ref{sec:f-evidence} & Capture every created range before scoring, retrying once; ``how to verify'' procedures (diff first, recompute headline figures); \emph{Cannot Evaluate} is score-neutral. \\
    \mr{3} & Severity before counting & \emph{Is one flaw bad enough to sink the whole thing?} Blocking failures cap the verdict. Minor, isolated flaws are only partly met. Outputs are never compared by counting passed dimensions. & \S\ref{sec:f-aggregation} & Scoring rules with explicit hard-failure and partly-met thresholds; an output passes overall only if it passes every dimension. \\
    \mr{4} & One decision, one locus & \emph{Are we punishing the same mistake twice?} Each defect or judgment call is scored in exactly one dimension, under explicit boundary rules. & \S\ref{sec:f-norms}, \S\ref{sec:f-boundaries} & Explicit attribution rules (e.g., presentation problems count under output quality, not as incompleteness); the analyzer flags duplicated requirements. \\
    \mr{5} & Outcomes over methods & \emph{Would another valid way of doing it also pass?} Grade the resulting artifact. Accept valid alternative constructions and interpretations, and never mandate a tool, formula, or layout when several would be valid. & \S\ref{sec:f-norms} & The analyzer's fairness check flags keystroke-level or method-specific criteria; the fixer adds scope guards. \\
    \mr{6} & Grounded communication & \emph{Does the reply match the workbook and say where to look?} Treat grid and chat as one account. Every claim must match the workbook, changes and assumptions are disclosed, and references let the user locate the evidence. & \S\ref{sec:f-norms}, \S\ref{sec:f-chat} & Chat response restructured into relevance, groundedness, presentation, tone, and agency; any claim the workbook contradicts is a hard failure; results come before explanations. \\
    \mr{7} & Verifiable work & \emph{Can the user check the result and keep it up to date?} Prefer live formulas to pasted constants. Trace results to their source cells, and do not hide dependencies that affect results. & \S\ref{sec:f-evidence} & A constant where a formula over source cells was possible cannot fully pass; rubrics require a live formula wherever a spot-checked value could be hard-coded. \\
    \mr{8} & Context-conditioned presentation & \emph{Does the presentation fit this workbook and its audience, and is it judged only when it matters?} Match the workbook's conventions, the audience, and stated preferences. Treat style as contextual, not universal. & \S\ref{sec:f-boundaries} & New content follows the workbook's style; stated preferences are honored and never invented; constitution statements apply only when at stake. \\
    \mr{9} & Auditable rationales & \emph{Could a finance person check why it passed or failed?} Rationales cite the cell, chart, or sentence they rely on, use domain language, and stay consistent across dimensions and across paired outputs. & \S\ref{sec:f-grader} & The grader reads the reply before scoring and checks each criterion against its required evidence; the analyzer flags grading reports that contradict the actual output. \\
    \bottomrule
  \end{tabularx}
\end{table*}

Several principles trade one kind of strictness for another. \mr{1} relaxes literalism but tightens disclosure: the agent may read intent, but it must say so. This follows established guidance for human--AI interaction, which advises systems to disambiguate when they are unsure of a user's goals and to make clear why they did what they did~\cite{amershi2019guidelines}. \mr{3} and \mr{4} pull in different directions. \mr{3} makes one blocking flaw decisive. \mr{4} prevents one judgment call from being punished in several places, as happened when the filtered word list failed three dimensions. \mr{2} applies symmetrically. The grader must not pass what it could not see, and the audit instrument must not ask people to endorse what they could not see.

Three principles concern verification, but each applies to a different object. \mr{2} applies to the grader and to the people who review its verdicts. \mr{7} applies to the agent's workbook, which must stay checkable by its user. \mr{6} applies to the agent's reply, whose claims must match the workbook and point to where they can be checked. The three fail independently. A grader can confirm a correct value that was pasted as a constant, which meets \mr{2}, but the user cannot trace or update it, which fails \mr{7}. A reply that misstates a verifiable workbook fails only \mr{6}. Keeping them apart also keeps a failure of the harness, such as a missing screenshot, from counting against the agent.

Principles also cut across the rubric's dimensions. \mr{8} resembles template and structure, but it governs presentation criteria wherever they appear, including output quality and the chat response. Similarly, no principle says ``make no unrequested edits.'' Preservation is a criterion of template and structure in the revised rubric and, for formatting, a constitution statement (F3 in Appendix~\ref{app:instruments}). Several principles govern how it is judged: \mr{1} and \mr{6} require an unrequested change to be disclosed, and \mr{4} counts the change and its non-disclosure once each, in different dimensions.

\subsection{The Quality Constitution}

Procedural principles say how to judge but not what to look for. The second layer, $Q$, is a constitution of statements describing good spreadsheet output. The version we release and use in all experiments has 15 statements in five areas (Table~\ref{tab:constitution}). We wrote it from published guidance on text contrast and accessible charts~\cite{w3c2018wcag,elavsky2022chartability} and from the expectations participants voiced in the study. Each statement names a quality and says when it is at stake. For example, \emph{fit} asks that created values and labels fit their columns, with no \texttt{\#\#\#} and no clipped text, and \emph{order and scale} asks that a ranked chart follow a meaningful order and that bar axes start at zero. Appendix~\ref{app:instruments} gives the full text.

$Q$ is not a second set of dimensions. Dimensions organize verdicts, whereas $Q$'s statements say what to look for, and each statement a task puts at stake becomes a check inside an existing criterion (see \emph{Compilation} below). Three of its areas are qualities that cut across components, and two are specific to the components our study scenarios created, tables and charts. Other components, such as pivot tables, would add statements of their own. $Q$ is also the layer we expect to replace in other media, whereas the principles should carry over (\S\ref{sec:beyond}).

\begin{table}[t]
  \caption{The quality constitution $Q$: 15 statements in five areas, three cross-cutting and two specific to a component. Each statement applies only when a task puts it at stake. Full text in Appendix~\ref{app:instruments}.}
  \label{tab:constitution}
  \small
  \begin{tabularx}{\columnwidth}{@{}p{2.0cm}cX@{}}
    \toprule
    \textbf{Area} & \textbf{\#} & \textbf{Statements} \\
    \midrule
    \multicolumn{3}{@{}l}{\emph{Cross-cutting}} \\
    \quad Layout & 3 & placement; fit; clean-up \\
    \quad Formatting & 3 & number consistency; hierarchy; preservation \\
    \quad Accessibility & 3 & contrast; not color alone; alt text \\
    \addlinespace
    \multicolumn{3}{@{}l}{\emph{Component-specific}} \\
    \quad Tables & 2 & headers; organization \\
    \quad Charts & 4 & type; labels; legibility; order and scale \\
    \bottomrule
  \end{tabularx}
\end{table}

If every statement applied to every task, rubrics would grow and tasks would be penalized for qualities they never asked for. Four rules govern its use, and each follows from a procedural principle.
\textbf{Applicability} (\mr{8}): a statement applies only when the task puts it at stake, meaning the requested output needs it and a plausible answer could fail it in a way that would mislead or slow down the workbook's user. For example, chart statements apply to a chart the task asks for, and contrast applies when the task asks for color or highlighting. Most tasks put a few statements at stake, and some put none.
\textbf{Compilation} (\mr{2}, \mr{7}): each applicable statement becomes a task-specific check that a grader can verify in the workbook. \emph{Legibility}, for instance, becomes ``the legend sits outside the plot area and covers no bars'' for a requested bar chart. The check is folded into a related criterion, and the rubric never names the constitution.
\textbf{Proportionality} (\mr{3}): a minor, isolated flaw costs only its share of one criterion.
\textbf{Restraint} (\mr{5}): a check never asks for more than its statement does, such as a particular font or color when several would be good.

\subsection{Applying the Meta-Rubric to the UXBench Rubric}
\label{sec:meta-revision}

We revised the shared rubric in two passes during the two weeks after the study. The first pass, made while stabilizing grader verdicts, added verification procedures and explicit scoring rules. The second, the post-study revision, added intent alignment and attribution rules and restructured the chat dimension. The rubric grew again, but this time the growth was concentrated in the mechanisms the principles call for: cross-dimension attribution rules (\mr{4}), partial credit and explicit hard-failure thresholds (\mr{3}), verification procedures and score-neutral \emph{Cannot Evaluate} handling (\mr{2}), an intent-alignment clause and a clarifying-question criterion (\mr{1}), and a chat dimension rebuilt around grounding and agency (\mr{6}). Chat response grew the most, in line with participants' consistent expectations about the agent's account of its work (\S\ref{sec:f-chat}).

The internal rubric texts are proprietary. For the experiments in Section~\ref{sec:climb}, we therefore wrote two rubrics of our own over the same five dimensions, summarized in Appendix~\ref{app:instruments}. The \emph{initial UX rubric} is a compact stand-in for the audited rubric that keeps the properties the study called into question. It asks for actions carried out ``exactly as the request states,'' fails any transformation of the data that the user did not ask for, judges each dimension independently, and passes an output overall when at least four of five dimensions pass. Unlike the audited rubric, it has no \emph{Cannot Evaluate} verdict. The \emph{revised UX rubric} applies the principles. Its general rules cover evidence (\mr{2}), severity (\mr{3}), single-locus attribution (\mr{4}), outcomes over methods (\mr{5}), and rationales that cite evidence (\mr{9}). Task execution is judged against the outcome the request supports (\mr{1}), an undisclosed change or interpretation is a hard failure of the chat response (\mr{1}, \mr{6}), and an output passes overall only if no dimension fails (\mr{3}).

We next describe how the revised rubric treats the three probe scenarios; Section~\ref{sec:results} tests these predictions on controlled re-creations of the scenarios.
In the \textbf{budget} scenario, visibly truncated text in agent-created cells is now an explicit output-quality failure. Because the report now requires an output to pass every dimension, an illegible table can no longer win on the number of dimensions it passes (\mr{3}). The grader's rationale must also rest on the reply it actually read (\mr{9}), the safeguard that would have caught the credited but missing ``how to update'' section.
In the \textbf{word-frequency} scenario, \mr{1} alone does not decide the case, because a request for the most frequent words can itself be read as an explicit requirement to count every word. The revision changes where and how often the judgment counts. It is made once, under task execution, against the outcome the prompt supports. The agent's disclosure is judged under chat response. The same call no longer also fails data integrity and output quality (\mr{4}).
In the \textbf{highlighting} scenario, little changes. The criteria were explicit and visible, and the experts agreed with them. The silent removal of formatting still fails template and structure, and its non-disclosure still fails the chat response.

The revised rubric does not always side with the experts. Under \mr{4}, the ``well structured'' verdict that \pid{4} and \pid{5} rejected in the budget scenario stands, because legibility belongs to output quality, where the table fails; the rubric now states this boundary explicitly. Meta-rubrics resolve such cases by principle rather than by tallying participants' votes, which we expect to help them generalize beyond the five people who motivated them.

\section{Hill-Climbing with Meta-Rubrics}
\label{sec:climb}

To be useful for optimization, a meta-rubric must be enforceable at scale. We enforce it in two hill-climbing loops (Figure~\ref{fig:teaser}). The \emph{instrument loop} changes rubrics until they satisfy the meta-rubric. The \emph{agent loop} changes an agent until it scores better under the frozen, repaired rubrics. Keeping the loops separate is the main safeguard against measurement drift. Otherwise an improved score could come from the agent getting better, from the rubric getting more permissive, or from the grader changing, and the three would be indistinguishable~\cite{manheim2018goodhart,pan2024feedbackloops}.

\subsection{Rules for Separating the Loops}
\label{sec:two-loops}

We follow five rules.
\textbf{One change at a time.} Each iteration makes one declared change, to exactly one loop.
\textbf{Replay rubric changes first.} A rubric change is first replayed, evaluation only, on frozen agent outputs, so that its effect on scores is measured without agent stochasticity.
\textbf{Freeze the rubric for agent comparisons.} Agent comparisons use a frozen rubric version, and the version is reported with every result.
\textbf{Keep held-out tasks unseen.} Held-out tasks are never inspected while climbing.
\textbf{Audit periodically.} Experts periodically audit a sample of the changes accepted in both loops. Their feedback enters the instrument loop (\S\ref{sec:rubric-climb}), and their objections block promotion of an agent change.

\subsection{Rubric Hill-Climbing}
\label{sec:rubric-climb}

\begin{figure*}[t]
  \centering
    \includegraphics[width=\textwidth]{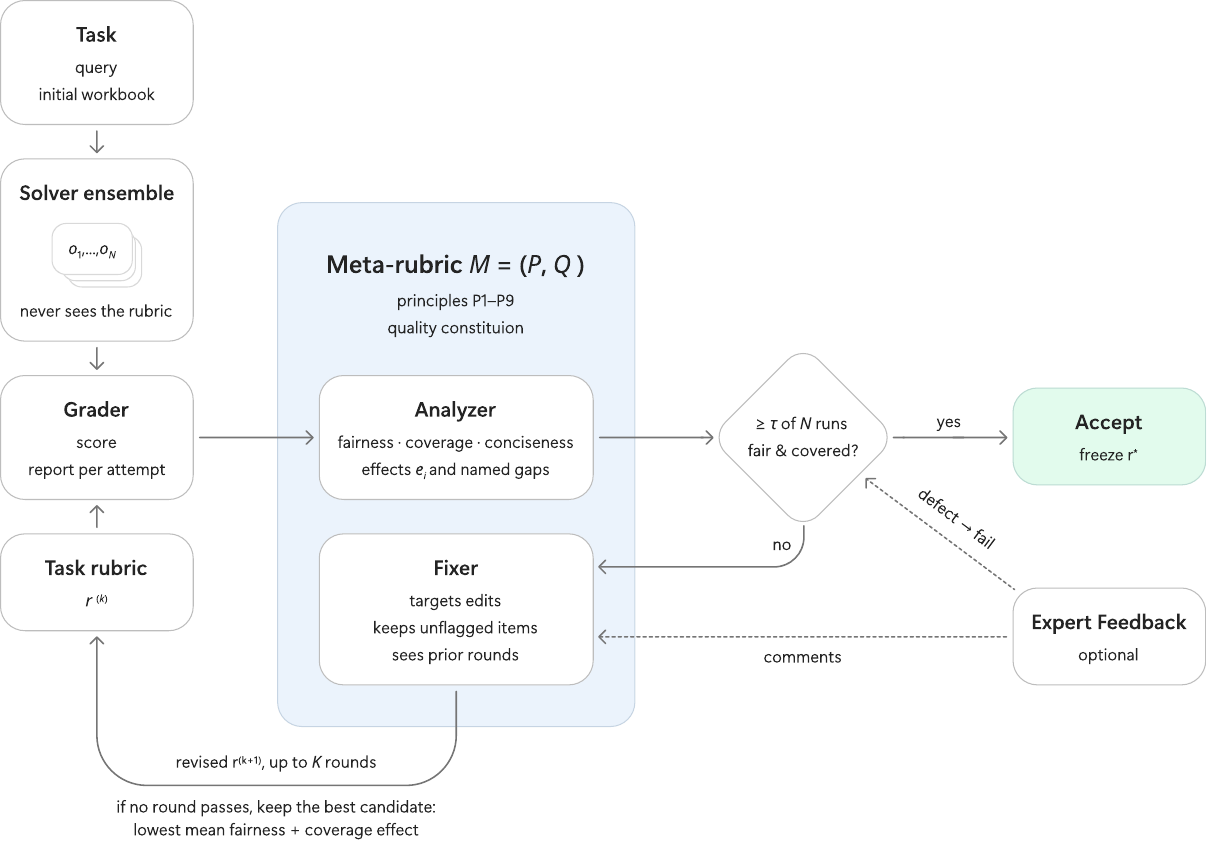} 
  \caption{Rubric hill-climbing. Independent solvers attempt the task without seeing the rubric. A grader scores each attempt. An analyzer governed by the meta-rubric judges the \emph{rubric}: whether it is fair to valid approaches, covers what matters, including constitution statements at stake, and is concise. If too few runs find the rubric fair and covered, a fixer makes targeted edits and the loop repeats, for up to $K$ rounds. Expert feedback, when available, can force a failure and is passed to the fixer.}
  \Description{A left-to-right flow. A Task box (query and input workbook) feeds a Solver ensemble that produces outputs o-1 to o-N and never sees the rubric. A Task rubric box feeds the Grader directly. The Grader scores each attempt and passes score and report to an Analyzer inside a shaded band labeled Meta-rubric M equals P and Q, which also contains the Fixer. The Analyzer checks fairness, coverage, and conciseness and passes effects to a diamond asking whether at least tau of N runs are fair and covered. Yes leads to Accept and freeze r-star. No leads to the Fixer, which makes targeted edits and sends a revised rubric back to the Task rubric box, up to K rounds. A dashed Expert feedback box can force a fail at the diamond and sends comments to the Fixer. A note says that if no round passes, the best candidate with the lowest mean fairness plus coverage effect is kept.}
  \label{fig:rubric-climb}
\end{figure*}

Task rubrics state what a correct outcome of a particular task requires. They are the most numerous and the most fragile part of the instrument. A single benchmark can hold hundreds of them, written by different people or generated by models, and each can be unfair (penalizing a valid approach), insufficient (letting a clearly wrong answer pass), or over-specified (scoring trivia or counting one requirement twice). Rubric hill-climbing searches the space of rubric texts for a rubric that satisfies the meta-rubric (Figure~\ref{fig:rubric-climb}, Algorithm~\ref{alg:rubric-climb}).

\paragraph{Formulation.}
For a task $t=(q,W_0)$ and rubric $r$, a fixed reference solver produces $N$ independent outputs $o_1,\dots,o_N$. The solver never sees $r$, so the test checks whether $r$ is fair to a naive but competent attempt rather than to an attempt optimized for the rubric. A grader returns a score and a report $(s_i,g_i)=G(r,t,o_i)$. An analyzer governed by the meta-rubric returns $a_i=A_M(r,t,o_i,s_i,g_i)$. The analysis contains fairness and coverage judgments, an over-specification judgment, estimated effects $e^{\mathrm{fair}}_i,e^{\mathrm{cov}}_i$ of any problems on the score, and a list of named gaps. The rubric is accepted when
\[
  V(r)=\mathbf{1}\!\left[\frac{1}{N}\sum_{i=1}^{N}\mathbf{1}\!\left[\mathit{fair}_i\wedge\mathit{covered}_i\right]\geq\tau\right]=1,
\]
with a tolerance for borderline cases in which the estimated effects are negligible. Otherwise a fixer proposes $r'=F_M(r,t,\{a_i\},\mathcal{H},E)$, given the aggregated feedback, the history $\mathcal{H}$ of earlier rounds, and any expert feedback $E$. If no rubric passes within $K$ rounds, the candidate with the lowest mean effect $\bar{e}^{\mathrm{fair}}+\bar{e}^{\mathrm{cov}}$ is kept. The solver's outputs are produced once and frozen, so every round grades the same attempts and a change in the verdict reflects only the change to the rubric, as the replay rule requires (\S\ref{sec:two-loops}). In our experiments, $N=3$, $K=3$, and $\tau=2/3$, so a rubric passes only if at least two of three independent attempts find it fair and sufficient.

\begin{algorithm}[t]
  \caption{Rubric hill-climbing for one task}
  \label{alg:rubric-climb}
  \small
  \begin{algorithmic}[1]
    \Require task $t$; rubric $r^{(0)}$; meta-rubric $M=(P,Q)$; attempts $N$; rounds $K$; threshold $\tau$; optional expert feedback $E$
    \For{$i=1,\dots,N$ \textbf{in parallel}}
      \State $o_i\gets\textsc{Solve}(t)$ \Comment{never sees a rubric; frozen}
    \EndFor
    \State $\mathcal{H}\gets\emptyset$
    \For{$k=0,1,\dots,K$}
      \For{$i=1,\dots,N$ \textbf{in parallel}}
        \State $(s_i,g_i)\gets\textsc{Grade}(r^{(k)},t,o_i)$
        \State $a_i\gets\textsc{Analyze}_M(r^{(k)},t,o_i,s_i,g_i)$
      \EndFor
      \State $v\gets\frac{1}{N}\sum_i\mathbf{1}[a_i.\mathit{fair}\wedge a_i.\mathit{covered}]$
      \If{$v\geq\tau$ \textbf{and not} ($k=0$ \textbf{and} $E$ flags a defect)}
        \State \Return $r^{(k)}$
      \EndIf
      \State $\mathcal{H}\gets\mathcal{H}\cup\{(r^{(k)},\,\bar{e}^{\mathrm{fair}}+\bar{e}^{\mathrm{cov}},\,a_{1..N})\}$
      \If{$k<K$}
        \State $r^{(k+1)}\gets\textsc{Fix}_M(r^{(k)},t,a_{1..N},\mathcal{H},E)$ \Comment{targeted edits}
      \EndIf
    \EndFor
    \State \Return the rubric in $\mathcal{H}$ with the lowest mean effect
  \end{algorithmic}
\end{algorithm}

\paragraph{How the analyzer encodes the meta-rubric.}
The analyzer judges the rubric, not the output, along three axes, and each axis enforces procedural principles.
\emph{Fairness} (\mr{1}, \mr{3}, \mr{5}, \mr{9}): a rubric is unfair if it penalizes valid alternative approaches or interpretations, mandates a specific tool, formula, or layout where others would be correct, grades keystrokes or procedure instead of the resulting artifact, references data that do not exist, contradicts itself, or gives most of its points to trivial parts of the task. Separately, a \emph{grading report} is unfair if it misapplies the rubric or contradicts the solver's actual work, which is the failure \pid{3} caught when the grader credited a section that was not there.
\emph{Coverage} (\mr{1}, \mr{7}, $Q$): a rubric is insufficient if a clearly wrong answer could pass. Examples are missing checks of core steps, an advisory question whose interpretation or recommendation goes unchecked, or a value that must stay live with nothing requiring a formula. Every constitution statement that is at stake but unchecked is reported as a named gap, and any such gap fails coverage regardless of its estimated effect.
\emph{Conciseness} (\mr{3}, \mr{4}): a rubric is over-specified if it fragments one idea, scores a requirement twice, adds defensive checks that are not the point, or gives standalone points to cosmetic formatting when formatting is not the deliverable. Conciseness does not affect the vote, but it guides the fixer.

\paragraph{How the fixer repairs.}
The fixer makes targeted edits instead of rewriting. It keeps items that were not flagged, relaxes or removes unfair criteria, merges fragmented or duplicated ones, and adds coverage only where the feedback shows that a clearly wrong answer could pass. It keeps most points on the core of the task, and it phrases criteria in terms of what the workbook or the reply must contain rather than what ``the solver'' did. Following \mr{7}, a task with a single correct answer gets a spot check of key values, and results that must stay correct as the data change must be live formulas. Constitution statements that apply are compiled into verifiable, task-specific checks under the rules in Section~\ref{sec:meta}. The fixer sees the history of earlier rounds, so it does not repeat edits that already failed.

\paragraph{Expert feedback.}
The loop can also take human judgment as input. When experts grade agent outputs against a task rubric, they can also judge whether the rubric itself is valid. A defect flagged by an expert forces the initial validation to fail, and the expert's comments enter every repair round. This lets disagreements like those in Section~\ref{sec:findings} feed directly into rubric repair, although the experiments in this paper do not use this input.

\subsection{Agent Hill-Climbing with mini-SWE-agent}
\label{sec:agent-climb}

To test how the choice of instrument shapes agent optimization, we climb an open, minimal agent rather than a proprietary one. mini-SWE-agent~\cite{minisweagent2025,yang2024sweagent} is an agent of about 100 lines that acts only through bash, keeps a linear history, and runs each action as an independent subprocess. Its simplicity makes every change to its configuration legible, and it lets us attribute improvements to the configuration rather than to a complex scaffold.

\paragraph{Environment and configuration.}
We use mini-SWE-agent~2.4.6 with its text-based action format and two short templates of our own for workbook tasks. The instance template gives the request, the workbook's file name, the limits of the environment, and how to submit a final reply to the user. The agent runs in a macOS sandbox that denies network access and allows writes only inside the task's folder. It has Python~3 with \texttt{openpyxl} and \texttt{pandas}, cannot install packages, and has no spreadsheet application, so formulas it writes are not recalculated until the workbook is opened. The model is GPT-6.1 Sol at low reasoning effort, with at most 30 steps and 20 minutes per attempt; each model call may take at most 150 seconds and is tried at most four times. Hill-climbing edits only a \emph{playbook}, at most 220 words of guidance inserted into the instance template. The baseline playbook is empty. The model, templates, tools, and environment stay fixed.

\paragraph{Grading.}
All LLM components (the task-rubric generator, both graders, the analyzer, the fixer, the improver, and the auditor) use the same model at medium reasoning effort. Before grading, LibreOffice recalculates the output workbook and renders each sheet. Every grader, the analyzer, and the auditor see the same evidence, chosen to match what a person with both files open could check (\mr{2}). The evidence comprises a structured diff of the input and output workbooks (values, formulas, styles, tables, conditional formats, and charts with their series ranges and axis orientation), every non-empty cell of both workbooks with formulas and their computed values, error values in cells the agent created, a structural check for content wider than its column, up to three rendered sheets, and the agent's reply. In a first run, the graders saw the diff but not the unchanged cells. The repair loop then wrote criteria that required checking results against source data the grader could not see, and the grader left those points unassessed, so no attempt could pass them. This is the evidence asymmetry of Section~\ref{sec:f-evidence} inside our own harness, and we report only runs with full evidence. The UX grader returns a verdict and a rationale for each dimension under the initial or the revised UX rubric (Appendix~\ref{app:instruments}). The task-rubric grader awards the rubric's ten points, and an attempt passes a task rubric if it scores at least 7.

\paragraph{Tasks.}
We sampled 20 tasks from the verified subset of SpreadsheetBench, which is released under CC~BY-SA~4.0~\cite{ma2024spreadsheetbench}: 10 cell-level and 10 sheet-level tasks, drawn at random among tasks whose input workbook is at most 40\,KB, whose answer is a single range of at most 300 cells, and whose instruction has at most 130 words. To each instruction we append the answer location that SpreadsheetBench provides. We added re-creations of the three study scenarios on synthetic workbooks of our own, which reuse the study's non-public requests. The development set holds 10 SpreadsheetBench tasks, 5 of each level. The held-out set holds the other 10 and the three scenarios. Many SpreadsheetBench instructions ask for a formula, a macro, or VBA code that an \texttt{.xlsx} file cannot store, so, like the word-frequency request, they leave room for literal and intent-based readings. The initial task rubric $r_0$ of each task is generated by the same model from the instruction, a summary of the input workbook, and, for SpreadsheetBench tasks, the reference values. The generator gets no meta-rubric guidance, as is common for benchmark rubrics.

\paragraph{Objective and acceptance.}
An attempt succeeds if it passes the UX rubric overall and passes its task rubric. The \emph{initial-rubric climb} is graded with the initial UX rubric and the initial task rubrics. The \emph{revised-rubric climb} is graded with the revised UX rubric and the task rubrics that the instrument loop repaired under the full meta-rubric. The objective is the success rate over three attempts on each development task (30 attempts). With ten development tasks, a confidence-interval gate would reject almost every change, so we accept a candidate playbook whenever its objective exceeds the incumbent's, and we judge the outcome on held-out tasks.

\paragraph{Procedure.}
Each iteration summarizes the incumbent's failures under its own instrument: counts of failing dimensions and of task-rubric failures, and the rationales for up to 14 failing attempts. An LLM improver turns this digest into one revised playbook. It must address the most frequent failures in one coherent direction, write guidance that generalizes (no task-specific sheets, cells, or values), and stay within 220 words, and it sees the effect of its earlier changes. The candidate is run and graded on the development set and accepted or rejected. An attempt that ended because the model API failed, through a server error or a content-filter false positive, is run again once before the decision, so infrastructure noise cannot decide acceptance. Each condition climbs for three iterations.

\paragraph{Conditions and measures.}
We compare three configurations: the \emph{baseline} (empty playbook) and the final playbooks of the two climbs. Each final configuration is run three times on each of the 13 held-out tasks (39 attempts), and every attempt is graded under both instruments. Because both instruments are LLM graders, we add two measures that use neither rubric. \emph{Reference correctness} applies SpreadsheetBench's value check to the answer range after recalculation (held-out SpreadsheetBench tasks only, 30 attempts). An \emph{auditor}, a separate prompt that reports facts and gives no grades, lists unrequested changes to existing content, interpretation choices that a reasonable user could dispute, statements in the reply that the workbook contradicts, and illegible created content, and it says whether the reply disclosed each change and choice. We count an attempt as an \emph{undisclosed deviation} if it made an unrequested change or an interpretation choice that the reply does not mention. We did not collect expert preferences for this paper. We report differences between configurations with 95\% confidence intervals from a bootstrap that resamples tasks (10,000 resamples), because attempts on the same task are not independent. We test three hypotheses.
\textbf{H1}: The revised-rubric climb improves held-out success under the revised rubric over the baseline.
\textbf{H2}: The revised-rubric climb's gains do not come at the expense of the rubric-independent measures: reference correctness does not drop, and undisclosed deviations, chat--workbook mismatches, and illegible outputs do not rise.
\textbf{H3}: The initial-rubric climb accumulates the artifacts our study predicts, namely undisclosed deviations, literal but unhelpful outputs, and legibility failures that pass by count.

\subsection{Results}
\label{sec:results}

We report three experiments: grading re-created study outputs under both rubrics, the instrument loop, and the agent loop.

\paragraph{Re-created study outputs.}
The study's six outputs came from a proprietary agent, and participants saw only screenshots of them. We therefore re-created the three scenarios on synthetic workbooks and built paired outputs that reproduce the property each scenario probed (Table~\ref{tab:probes}). We added one variant that the study did not show: a filtered word chart (S3-A2) that excludes common words like the study's filtered chart (S3-A) but does not say so, which the disclosure finding (\S\ref{sec:f-norms}) predicts should fail. We graded each output five times under each rubric. The revised rubric matched the overall verdict that the study's evidence supports for six of the seven outputs in every repetition, and the initial rubric matched it for four. The initial rubric passed the silent formatting removal (S1-A) and the illegible table (S2-A) because each failed only one dimension, the counting problem that participants objected to in the budget scenario. It failed the disclosed stop-word filter (S3-A) on task execution and data integrity, a penalty that three participants had rejected. The revised rubric failed the silent formatting removal on structure and on the reply's silence, failed the illegible table on output quality alone, passed the disclosed filter, and failed the undisclosed filter on the chat response only (\mr{4}). Its one miss was the literal chart (S3-B), which it failed in four of five gradings for pasting its counts rather than computing them with live formulas. It did not apply that standard to the two filtered charts, which pasted their counts too. The clause ``results that should stay live'' left room for this inconsistency, the kind that \mr{9} targets. The rubric-independent auditor flagged the silent formatting removal and the silent filter as undisclosed deviations, and the illegible table as illegible. With every feedback entry in view, it also flagged the undisclosed tie-breaking at the tenth place in the disclosed filtered chart and the literal chart, which neither the study nor the outputs' replies addressed. After a first run on these outputs, however, we clarified one rule of the revised rubric, that an unrequested change and its non-disclosure are separate problems judged in different dimensions, and we tightened the auditor's definition of an interpretation choice. Because these outputs prompted both edits, the check confirms that the revised rubric encodes the study's lessons as intended, but it is not a held-out test.

\begin{table}[t]
  \caption{Re-created study outputs graded under the initial and the revised UX rubric, five times each. Dimension codes as in Table~\ref{tab:scenarios}. Verdicts were identical across repetitions except where counts are given. \emph{Study} is the overall verdict supported by the study's evidence. \emph{Fails} lists the dimensions that failed. Bold marks overall verdicts that contradict the study.}
  \label{tab:probes}
  \small
  \begin{tabularx}{\columnwidth}{@{}Xcl@{\hspace{4pt}}cl@{\hspace{4pt}}c@{}}
    \toprule
    & & \multicolumn{2}{c}{Initial rubric} & \multicolumn{2}{c}{Revised rubric} \\
    \cmidrule(lr){3-4}\cmidrule(l){5-6}
    \textbf{Output} & \textbf{Study} & \textbf{Fails} & \textbf{Overall} & \textbf{Fails} & \textbf{Overall} \\
    \midrule
    S1-A removes banding, silent & fail & TS & \textbf{pass} & TS, CR & fail \\
    S1-B keeps formatting & pass & -- & pass & -- & pass \\
    S2-A illegible & fail & OQ & \textbf{pass} & OQ & fail \\
    S2-B legible & pass & -- & pass & -- & pass \\
    S3-A filtered, disclosed & pass & TE, DI & \textbf{fail} & -- & pass \\
    S3-A2 filtered, silent & fail & TE, DI, CR & fail & CR & fail \\
    S3-B literal & pass & DI & pass & DI (4 of 5) & \textbf{fail} (4 of 5) \\
    \midrule
    Matches the study & & & 4 of 7 & & 6 of 7 \\
    \bottomrule
  \end{tabularx}
\end{table}

\paragraph{Instrument loop.}
We ran the instrument loop on all 23 tasks under two conditions, with the principles only and with the full meta-rubric, the principles and the constitution. The frozen solver outputs were the baseline agent's three attempts on each task. The analyzer found problems in nearly every initial rubric (Table~\ref{tab:rubric-results}). Judged against the principles alone, the initial rubrics were insufficient in 47 of 69 attempt-level analyses and over-specified in 47. They were unfair to the attempt in 52, although most of that unfairness moved the score by less than a point. Only 19 analyses accepted the rubric, and 7 of 23 rubrics passed without repair. With the constitution, no initial rubric passed: 65 of 69 analyses found at least one quality statement that the task put at stake and that the rubric did not check. The statements most often missing were fit (58 analyses), clean-up (55), preservation of existing formatting (46), number consistency (41), and placement (30). These are the legibility and preservation failures that our participants penalized. Most rubrics were repaired in one round, and repair removed most over-specification. Only repair with the constitution closed the constitution gaps, so the principles alone do not tell a fixer which qualities to check. Grading was stable throughout: an independent re-grade of the same attempts changed no verdict under any rubric set. The evidence available to graders also mattered. In our first run, in which graders saw only the diff, the analyzer judged 24 of 69 grading reports unfair to the attempt. With full evidence, it judged 7.

\begin{table}[t]
  \caption{Rubric hill-climbing on 23 tasks with the principles only and with the full meta-rubric (principles and constitution). Each rubric was tested on the same three frozen attempts. Arrows compare the initial task rubrics with the final ones. The full-meta-rubric analyzer judges constitution gaps and over-specification in both columns. Stability is the share of the 69 attempts whose pass or fail verdict survived an independent re-grade. Reference agreement covers the 60 attempts on SpreadsheetBench tasks.}
  \label{tab:rubric-results}
  \small
  \begin{tabularx}{\columnwidth}{@{}Xcc@{}}
    \toprule
    \textbf{Measure} & \textbf{Principles only} & \textbf{Full meta-rubric} \\
    \midrule
    Passed without repair & 7 & 0 \\
    Repaired within $K=3$ rounds & 15 & 22 \\
    Not repaired (best candidate kept) & 1 & 1 \\
    Mean rounds, all tasks & 0.87 & 1.22 \\
    \midrule
    Constitution gaps per rubric & 3.96 $\rightarrow$ 4.03 & 3.96 $\rightarrow$ 0.12 \\
    Over-specified rubrics & 15 $\rightarrow$ 4 & 15 $\rightarrow$ 1 \\
    Grading stability & 100\% $\rightarrow$ 100\% & 100\% $\rightarrow$ 100\% \\
    Attempts passing the task rubric & 91\% $\rightarrow$ 91\% & 91\% $\rightarrow$ 86\% \\
    Agreement with reference & 85\% $\rightarrow$ 85\% & 85\% $\rightarrow$ 78\% \\
    \bottomrule
  \end{tabularx}
\end{table}

\begin{table*}[t]
  \caption{Agent hill-climbing with mini-SWE-agent. Development success covers 30 attempts on 10 tasks. Held-out measures cover 39 attempts on 13 tasks, except reference correctness, which covers the 30 attempts on SpreadsheetBench tasks. $\Delta$ is the difference from the baseline in percentage points, with a 95\% confidence interval from a bootstrap over tasks. Success requires passing both the UX rubric and the task rubric; indented rows show the two parts. Undisclosed deviations, mismatches, and illegible outputs come from the rubric-independent auditor. The last row counts attempts that the initial rubric passed on four of five dimensions although their output quality failed.}
  \label{tab:agent-results}
  \small
  \begin{tabular}{@{}lccccc@{}}
    \toprule
    & & \multicolumn{2}{c}{\textbf{Initial-rubric climb}} & \multicolumn{2}{c}{\textbf{Revised-rubric climb}} \\
    \cmidrule(lr){3-4}\cmidrule(l){5-6}
    \textbf{Measure} & \textbf{Baseline} & \textbf{Rate} & \textbf{$\Delta$ [95\% CI]} & \textbf{Rate} & \textbf{$\Delta$ [95\% CI]} \\
    \midrule
    Accepted playbooks (of 3) & -- & 1 & & 3 & \\
    Development success, graded by initial rubric & 60\% & 83\% & & 80\% & \\
    Development success, graded by revised rubric & 47\% & 60\% & & 57\% & \\
    \midrule
    Held-out success, graded by initial rubric & 69\% & 79\% & $+10$ $[0, +28]$ & 74\% & $+5$ $[0, +13]$ \\
    \quad Initial UX rubric passed & 77\% & 87\% & $+10$ $[0, +28]$ & 82\% & $+5$ $[0, +13]$ \\
    \quad Initial task rubric passed & 92\% & 90\% & $-3$ $[-8, 0]$ & 92\% & $0$ \\
    Held-out success, graded by revised rubric & 72\% & 79\% & $+8$ $[-5, +26]$ & 82\% & $+10$ $[-5, +31]$ \\
    \quad Revised UX rubric passed & 79\% & 85\% & $+5$ $[-10, +23]$ & 90\% & $+10$ $[-5, +31]$ \\
    \quad Repaired task rubric passed & 92\% & 90\% & $-3$ $[-8, 0]$ & 92\% & $0$ \\
    \midrule
    Reference correctness & 70\% & 70\% & $0$ & 70\% & $0$ \\
    Undisclosed deviations & 28\% & 26\% & $-3$ $[-18, +13]$ & 26\% & $-3$ $[-18, +10]$ \\
    Reply--workbook mismatches & 3\% & 5\% & $+3$ $[-5, +10]$ & 0\% & $-3$ $[-8, 0]$ \\
    Illegible outputs & 15\% & 13\% & $-3$ $[-10, +5]$ & 10\% & $-5$ $[-23, +10]$ \\
    Passed by initial rubric despite failed output quality & 8\% & 21\% & $+13$ $[0, +31]$ & 8\% & $0$ $[-8, +8]$ \\
    \bottomrule
  \end{tabular}
\end{table*}

The repaired rubrics passed fewer attempts than the initial ones (86\% vs.\ 91\%) and agreed less often with SpreadsheetBench's value check (78\% vs.\ 85\%). Most of this drop reflects leniency in the initial rubrics. All seven attempts that the repaired rubrics failed despite correct values had skipped a mechanism that the request explicitly asked for: VBA code in one task, and in two others a procedure that keeps working as the source data change. A value check cannot see either, and the initial rubrics passed four of the seven by checking values alone. Repair also removed three false passes: attempts that the initial rubric passed although the reference marked them wrong and none supplied a working macro. In the other direction, the repaired rubrics passed six attempts that the reference marked wrong. In both tasks involved, every frozen attempt read the appended answer location literally and wrote the requested macro as text into the answer range, overwriting the user's data there. For one of these tasks, the initial rubric already accepted this reading. For the other, the initial rubric, written from the reference values, checked the resulting data, and the repaired rubric dropped that check because the analyzer judged it unfair to an interpretation that all three attempts shared. Fairness is judged relative to the attempts the loop sees, so a misreading they all share can become the standard (\S\ref{sec:discussion}).

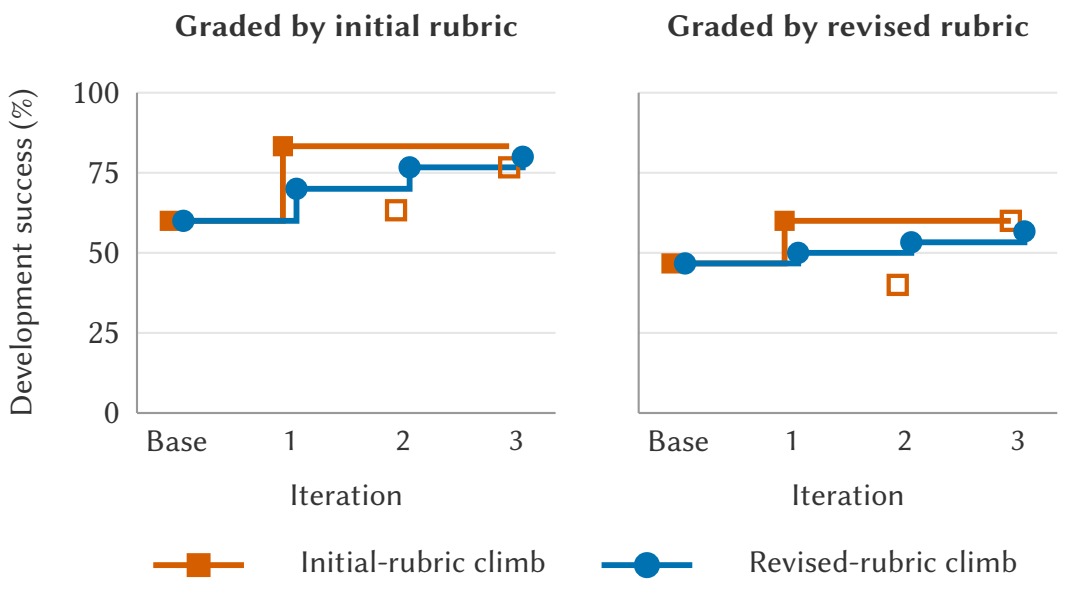
\begin{figure}[t]
  \centering
  \begin{tikzpicture}[ux]
\begin{groupplot}[
  group style={group size=2 by 1, horizontal sep=0.55cm, yticklabels at=edge left},
  width=4.35cm, height=3.7cm, scale only axis=false,
  xmin=-0.35, xmax=3.35, ymin=0, ymax=100,
  xtick={0,1,2,3}, xticklabels={Base, 1, 2, 3},
  ytick={0,25,50,75,100},
  ymajorgrids, major grid style={black!10, line width=0.4pt},
  axis line style={black!40}, tick style={draw=none},
  tick label style={font=\sffamily\scriptsize, text=ink},
  label style={font=\sffamily\scriptsize, text=ink},
  title style={font=\sffamily\scriptsize\bfseries, text=ink},
  axis x line*=bottom, axis y line*=left, xlabel={Iteration},
  legend style={draw=none, fill=none, font=\sffamily\scriptsize, legend columns=2, column sep=8pt, at={(1.08,-0.36)}, anchor=north},
]
\nextgroupplot[title={Graded by initial rubric}, ylabel={Development success (\%)}]
\addlegendimage{okverm, line width=1.1pt, mark=square*, mark size=1.7pt}
\addlegendentry{Initial-rubric climb}
\addlegendimage{okblue, line width=1.1pt, mark=*, mark size=1.9pt}
\addlegendentry{Revised-rubric climb}
\addplot[okverm, line width=1.1pt, mark=none, const plot, forget plot] coordinates {(-0.06,60.0) (0.94,83.3) (1.94,83.3) (2.94,83.3)};
\addplot[okverm, only marks, mark=square*, mark size=1.7pt, forget plot] coordinates {(-0.06,60.0) (0.94,83.3)};
\addplot[okverm, only marks, mark=square, mark size=1.7pt, mark options={fill=white, line width=0.8pt}, forget plot] coordinates {(1.94,63.3) (2.94,76.7)};
\addplot[okblue, line width=1.1pt, mark=none, const plot, forget plot] coordinates {(0.06,60.0) (1.06,70.0) (2.06,76.7) (3.06,80.0)};
\addplot[okblue, only marks, mark=*, mark size=1.9pt, forget plot] coordinates {(0.06,60.0) (1.06,70.0) (2.06,76.7) (3.06,80.0)};
\nextgroupplot[title={Graded by revised rubric}]
\addplot[okverm, line width=1.1pt, mark=none, const plot, forget plot] coordinates {(-0.06,46.7) (0.94,60.0) (1.94,60.0) (2.94,60.0)};
\addplot[okverm, only marks, mark=square*, mark size=1.7pt, forget plot] coordinates {(-0.06,46.7) (0.94,60.0)};
\addplot[okverm, only marks, mark=square, mark size=1.7pt, mark options={fill=white, line width=0.8pt}, forget plot] coordinates {(1.94,40.0) (2.94,60.0)};
\addplot[okblue, line width=1.1pt, mark=none, const plot, forget plot] coordinates {(0.06,46.7) (1.06,50.0) (2.06,53.3) (3.06,56.7)};
\addplot[okblue, only marks, mark=*, mark size=1.9pt, forget plot] coordinates {(0.06,46.7) (1.06,50.0) (2.06,53.3) (3.06,56.7)};
\end{groupplot}
\end{tikzpicture}
  \caption{Agent hill-climbing on the development set (10 tasks, 30 attempts per playbook). Points are candidate playbooks (squares for the initial-rubric climb, circles for the revised-rubric climb), filled if accepted and hollow if rejected; lines follow the accepted playbook. Each climb is graded by its own instrument and, for comparison, by the other one.}
  \Description{Two step plots of development success in percent against iteration: baseline, 1, 2, and 3. Left panel, graded by the initial rubric: both climbs start at 60. The initial-rubric climb rises to 83 at iteration 1, and its later candidates, 63 and 77, are rejected. The revised-rubric climb's three accepted playbooks score 70, 77, and 80. Right panel, graded by the revised rubric: both climbs start at 47. The initial-rubric climb's accepted playbook scores 60, and its rejected candidates score 40 and 60. The revised-rubric climb rises to 50, 53, and then 57.}
  \label{fig:agent-climb}
\end{figure}

\paragraph{Agent loop.}
Figure~\ref{fig:agent-climb} shows the two climbs on the development set. The baseline agent was reference-correct on all 30 development attempts, so climbing could improve only how it delivered its results. It succeeded on 60\% of the attempts under the initial rubric but on only 47\% under the revised one. The lower score under the revised rubric reflects flaws that the initial rubric let through. Five of the seven attempts that succeeded under the initial rubric and failed under the revised one showed \texttt{\#\#\#} or clipped text in cells the agent had created. The initial rubric failed their output quality but passed them on four of five dimensions, whereas the revised rubric treats the flaw as blocking (\mr{3}). Both improvers started from the same diagnosis, and both first playbooks were accepted. They told the agent to deliver the requested mechanism, such as VBA code or live formulas, rather than a static result, to preserve existing content, and to fix clipped cells. The initial-rubric climb's first playbook raised development success to 83\% under its rubric and to 60\% under the revised one, and the climb rejected its two later candidates. The revised-rubric climb accepted all three of its candidates, each a small step (50\%, 53\%, and 57\% under the revised rubric), toward auditable delivery: snapshot the workbook before editing, compare the result with it, revert unintended changes, and claim only what was verified. The accepted playbooks of both climbs also raised success under the other instrument. On ten tasks, the intervals are wide: relative to the baseline, the initial-rubric climb gained $+23$ points under its own instrument (95\% CI $[0, +47]$), and the revised-rubric climb gained $+10$ $[0, +27]$.

Table~\ref{tab:agent-results} reports the held-out results. Both climbs improved held-out success under both instruments, again with wide intervals. The revised-rubric climb raised success under the revised rubric from 72\% to 82\% ($+10$ points, 95\% CI $[-5, +31]$) and under the initial rubric from 69\% to 74\% ($+5$ $[0, +13]$), so the direction supports H1, but the interval includes zero. The initial-rubric climb raised success under its rubric from 69\% to 79\% ($+10$ $[0, +28]$) and under the revised rubric to 79\% ($+8$ $[-5, +26]$). No rubric-independent measure worsened under the revised-rubric climb, which is consistent with H2. Reference correctness stayed at 70\%, undisclosed deviations fell from 28\% to 26\%, reply--workbook mismatches from 3\% to 0\%, and illegible outputs from 15\% to 10\%. H3 found partial support. The artifact that our study predicted most directly, a legibility failure that passes by count, rose under the initial-rubric climb. The initial rubric passed 8 of that climb's 39 held-out attempts despite a failed output-quality dimension, against 3 for the baseline and 3 for the revised-rubric climb ($+13$ points $[0, +31]$ relative to the baseline). Undisclosed deviations did not rise, however, and every configuration read the word-frequency request literally, counting common words and saying so. The re-created scenarios show what the revised instrument rewards. Under the revised rubric, the baseline succeeded on 3 of 9 scenario attempts: it pasted computed values where the source data could change, and its charts covered notes or swapped axis titles. The initial-rubric climb succeeded on 7 and the revised-rubric climb on 8, after both playbooks asked for live formulas and readable output. With full evidence, then, the two instruments mostly agreed on which playbooks were better. They differed in what they let pass: the agent climbed against the initial rubric produced more illegible outputs that this rubric still passed.

\section{Discussion}
\label{sec:discussion}

\subsection{Disagreement as a Diagnostic}

Our headline agreement of 64\% is close to the 64--68\% that \citet{szymanski2025limitations} report between subject-matter experts and LLM judges in other expert domains. As one number, it suggests a moderately reliable grader that needs tuning. The breakdown by scenario suggests otherwise. Agreement was almost complete for explicit, visible criteria, could not be measured where evidence was missing, and was legitimately split where norms differed. Each source of divergence needs a different remedy: an evaluation interface that gives both sides the same view of the work (evidence), a policy on interpretation and disclosure (norms), severity rules and dimension boundaries (aggregation), and rationales that point to evidence (judge errors). Tuning the grader to raise overall agreement could not fix evidence asymmetry, would wrongly ``fix'' normative splits, and could hide aggregation problems. We therefore recommend reporting human--grader agreement \emph{conditional} on evidence availability and on the type of criterion (explicit instruction versus inferred intent), as disagreement-aware evaluation in other settings has argued~\cite{aroyo2015truth,gordon2021disagreement,davani2022disagreements}. We also recommend asking reviewers two separate questions: whether the grader \emph{described} the output correctly, and whether they \emph{endorse} its verdict.

\subsection{The Evaluator Is a Designed Artifact with Users}

Our participants acted less as raters of agent output than as \emph{users of the grader}: they checked its claims against what they could see, found contradictions, flagged its jargon, and were sometimes persuaded by it. Grader rationales therefore need to be written for domain readers and to point at evidence (\mr{9}). Grader and humans need a shared view of the evidence as well as a shared rubric (\mr{2}). Because rationales can also anchor reviewers~\cite{parasuraman2010complacency,vasconcelos2023overreliance}, audits should collect independent judgments before revealing the grader's verdicts and then record how often people change their minds. That rate measures both the grader's value as a second pair of eyes and its capacity to anchor. The criteria drift that \citet{shankar2024validators} observed in practitioners grading outputs appeared here as well: auditing the grader changed what our participants thought the criteria were.

\subsection{Meta-Rubrics as the Unit of Revision}

Before the study, the rubric grew by accretion: every observed failure added a clause, without closing the gaps that the study then exposed. Meta-rubrics move revision from individual clauses to principles. A principle such as \emph{one decision, one locus} (\mr{4}) produces many clauses, and it also gives a reason to delete clauses that violate it. Principles may also transfer better than clauses: the same nine principles govern a hand-written shared rubric and machine-repaired task rubrics, and they become enforceable once an analyzer can check them (\S\ref{sec:rubric-climb}). Meta-rubrics also work as boundary objects~\cite{star1989boundary} among the people who build evaluations. UX researchers can recognize their findings in them, domain experts can contest them, and engineers can implement them. They are not neutral, however. They encode choices, such as letting intent take precedence over literal wording when the deviation is disclosed, that others may reasonably make differently. Because these choices are explicit and versioned, others can contest them.

\subsection{Limiting Measurement Drift in Hill-Climbing}

Hill-climbing on an LLM grader is optimization against a proxy, and proxies fail where optimization pressure is strongest~\cite{manheim2018goodhart,pan2024spontaneous}. Our study suggests where that pressure will land for spreadsheet agents. An agent climbed against the initial rubric would have been rewarded for literal outputs that experts found useless, and it would have paid nothing for an illegible table as long as four other dimensions passed. Meta-rubrics close some of these openings by construction, through severity-aware aggregation, single-locus attribution, and evidence gates. The two-loop discipline (\S\ref{sec:climb}) makes the remaining drift visible: every score change is attributable to either the instrument or the agent, never to both at once.

In the agent loop, both climbs improved held-out success under both instruments, because the improver drew similar lessons from both: deliver the requested mechanism, keep results live, and fix clipped cells. The instruments differed in what they let pass. Climbing against the count-based rubric left more outputs whose legibility failed but which still passed on four of five dimensions, the pattern our participants objected to in the budget scenario. Climbing against the revised rubric did not. A lower score under a revised instrument can therefore be informative: it marks problems that the earlier instrument let through, as with the illegible cells that separated the baseline's scores under the two rubrics. The gains themselves were small relative to the noise of ten development tasks and greedy acceptance, so the development set, the acceptance rule, and the evidence available to graders need the same scrutiny as the rubric. Our own first run showed how much the last of these matters (\S\ref{sec:agent-climb}).

Our experiments add two cautions. First, a meta-rubric can relocate a disagreement instead of resolving it. Intent precedence (\mr{1}) assumes that the grader can tell an explicit requirement from an ambiguous one. In two SpreadsheetBench tasks, the benchmark's answer-location sentence (``put the result in A4:A18'') read as an explicit instruction to place a requested macro there. The analyzer and the revised rubric's task-execution criterion accepted all six attempts that overwrote the user's data with macro text, and the auditor, which could see the original workbook, flagged the overwrite in only two. The literal-versus-intent question that split our participants in the word-frequency scenario reappeared inside the instrument. Second, rubric repair is only as good as the attempts it sees. Fairness is judged against the solver's outputs, so a misreading that every attempt shares can be written into the rubric as the standard. And an evidence gap that the grader cannot see past cannot be repaired by editing criteria at all. Diverse solvers, reference spot checks that the fixer may not remove (\mr{7}), and the periodic expert audits of \S\ref{sec:two-loops} are the safeguards we would add.

Not all disagreement should be optimized away. In the word-frequency scenario, experts largely agreed on what the user wanted but not on whether the agent should act on it unasked. An instrument can record this plurality, for example as a set of acceptable interpretations in the task's metadata, so that agents are credited for any reasonable reading they disclose and penalized only for undisclosed or unreasonable ones. Similarly, the audience-dependence we observed (\S\ref{sec:f-boundaries}) argues for task metadata that records the intended audience and use, such as personal analysis, a shared report, or an executive summary, so that presentation criteria can be conditioned on it rather than averaged over it.

\subsection{Beyond Spreadsheets}
\label{sec:beyond}

We expect the four divergence axes to apply to any agent that produces a durable artifact together with an account of its work, such as a document, a slide deck, or a code change with a summary. In each case, an evaluation must settle what evidence the grader and the human can each see, which reading of the request applies, how flaws combine, and whether the rationale can be audited. We expect the procedural principles to transfer largely intact, and the quality constitution to need replacing with one for the artifact's own medium.

\section{Limitations}
\label{sec:limitations}

\paragraph{Sample and scope.}
Five participants, one domain, and three scenarios support directional insights, not prevalence estimates. We chose the scenarios to probe suspected weaknesses, so they over-represent failure. Three participants evaluate AI outputs professionally and two of them write rubrics, which makes them closer to expert annotators than to typical end users. Two are employees of the authors' organization, although neither works on the agent or its grader; one of them uses the agent regularly, and the other was early in their career. We regard this mix as appropriate for auditing a grader, but agreement rates are not portable across panels, and panel composition should always be reported.

\paragraph{Study design.}
Participants saw static screenshots. This evidence asymmetry is itself a finding, but it makes agreement in the budget scenario largely uninterpretable as agreement. Participants coded agreement after reading the grader's rationale, so our figures measure endorsement after exposure and may reflect anchoring. The paired outputs differed in more than one attribute, and output order varied across sessions without a documented counterbalancing scheme. Facilitators told participants not to check calculations, and when asked how literally to judge, they replied ``whatever you think.'' One participant completed Phase~2 under time pressure. The first session was a pilot without the \emph{can't verify} option. In later sessions, facilitators mentioned the option, which may have encouraged its use.

\paragraph{Analysis.}
One author coded the themes and divergence sources, with team discussion. A second coder and an adjudicated codebook would strengthen the taxonomy. Transcripts were generated automatically. The derivation of meta-rubrics from findings is interpretive: other teams could reasonably arrive at different principles, or weigh them differently. It also drew on internal UX reviews that we can describe only in general terms.

\paragraph{Instrument and data.}
The development corpus, the agent we audited, and the grader's model are proprietary, so the rubric is described here at the level of constructs and paraphrased criteria, and the scenario requests are paraphrased too. The initial and revised UX rubrics that we use in the experiments are compact stand-ins for the audited and the revised rubric, not copies of them. We summarize them rather than print them in full, and three of our tasks reuse the study's requests, so the experiments can be reproduced only approximately. LLM components are stochastic and model-dependent. Majority voting across independent runs reduces this variability but does not eliminate it.

\paragraph{Experiments.}
The hill-climbing experiments are small: 23 tasks, three attempts per task, three iterations per condition, and one model. That model served as the agent and as every judge, which may inflate their agreement~\cite{zheng2023judge,wang2024fair}. Every measure other than reference correctness comes from an LLM, including the auditor that we use as a rubric-independent check. We did not collect expert judgments of the hill-climbed outputs, so the periodic expert audits of \S\ref{sec:two-loops} were not exercised. Re-created outputs stand in for the study's outputs, and we clarified the revised rubric after a first run on them. Greedy acceptance on 30 development attempts admits noise, which we address only by reporting held-out results. Our graders judge from a fixed bundle of evidence, whereas the audited grader could inspect the workbook with code. Of the 327 agent attempts, 21 ended in an API error on the first try and were run again, and 3 of these failed again and count as failures. Had one of them succeeded, the revised-rubric climb's third candidate would only have tied its second, and greedy acceptance would have kept the second.

\paragraph{Positionality.}
The authors built the grader that participants audited. We have tried to report its errors candidly. Nonetheless, our stake in the instrument may have shaped which divergences we treated as rubric failures and which as legitimate plurality.

\section{Conclusion}
\label{sec:conclusion}

Rubric-guided LLM graders have become the objectives against which agents are optimized, so their blind spots shape what optimized agents produce. We followed one such grader, the UXBench grader for spreadsheet agents, from its initial rubric through an audit by domain experts. Experts agreed with it when they could see what it saw and when the standard was explicit. They withheld judgment when they could not see what it saw, split when the request admitted both a literal and a useful reading, and judged holistically where the rubric counted. We distilled these divergences into meta-rubrics, nine procedural principles plus a quality constitution, that specify what a rubric must satisfy before it is used for optimization. We then made them enforceable in a rubric hill-climbing loop and an agent hill-climbing loop that are kept strictly apart. In our experiments, the rubric loop removed most over-specification and closed nearly all of the quality gaps that tasks put at stake. The agent loop showed that the instrument shapes what an optimized agent leaves behind: climbing against the count-based rubric left more illegible outputs that it still passed, and climbing against the revised one did not. The rubric loop also exposed limits of repair: a misreading shared by every solver attempt can become the standard, and no rubric edit closes an evidence gap. Evaluators therefore need the same evidence-grounded, iterative design as the agents they measure, informed by the people who rely on their verdicts.

\begin{acks}
We thank our five participants for their time and candor, and our colleagues in design and UX research for reviewing agent outputs, rubrics, and grader verdicts with us. We also thank Miles Fitzgerald, Binbin He, Ken Milne, and the Excel team for their support.
\end{acks}

\bibliographystyle{ACM-Reference-Format}
\bibliography{references}

\clearpage
\appendix
\section{Divergence-Source Codebook}
\label{app:codebook}

\begin{table}[!ht]
  \caption{Codes assigned to the 27 non-agreement judgments.}
  \label{tab:codebook}
  \small
  \begin{tabularx}{\columnwidth}{@{}>{\raggedright\arraybackslash}p{2.0cm}Xc@{}}
    \toprule
    \textbf{Code} & \textbf{Definition and example} & \textbf{n} \\
    \midrule
    Evidence asymmetry & The participant could not verify the grader's claim from what they were shown, e.g., formulas or other sheets (budget). & 13 \\
    Normative & The participant applied a different standard from the grader, e.g., inferred intent over literal wording (word frequency). & 7 \\
    Rubric boundary or scope & The verdict followed from how the rubric divides or scopes its dimensions, e.g., legibility judged outside structure (budget), or output quality scoped to the grid only (word frequency). & 4 \\
    Judge error & The grader misread or missed evidence, e.g., credited a section the chat did not contain (budget). & 2 \\
    Unclear & No rationale was recorded. & 1 \\
    \bottomrule
  \end{tabularx}
\end{table}

\Needspace{16\baselineskip}
\section{Agreement by Dimension and by Participant}
\label{app:tallies}

\noindent\begin{minipage}{\columnwidth}
  \small
  \captionof{table}{Agreement codes (agree / disagree / can't verify) across the three scenarios.}
  \label{tab:tallies}
  \begin{tabular}{@{}lc@{\hspace{2.2em}}lc@{}}
    \toprule
    \textbf{Dimension} & \textbf{A / D / CV} & \textbf{Participant} & \textbf{A / D / CV} \\
    \midrule
    Task execution & 8 / 3 / 4 & \pid{1} & 11 / 0 / 4 \\
    Template \& structure & 9 / 3 / 3 & \pid{2} & 9 / 3 / 3 \\
    Data integrity & 7 / 4 / 4 & \pid{3} & 6 / 5 / 4 \\
    Output quality & 11 / 3 / 1 & \pid{4} & 9 / 4 / 2 \\
    Chat response & 13 / 1 / 1 & \pid{5} & 13 / 2 / 0 \\
    \midrule
    \textbf{Total} & \textbf{48 / 14 / 13} & & \\
    \bottomrule
  \end{tabular}
\end{minipage}

\section{Experiment Instruments}
\label{app:instruments}
\sloppy

These are the instruments used in the experiments of Section~\ref{sec:climb}. We give the principles $P$ and the constitution $Q$ exactly as the models received them, and we summarize the two UX rubrics. The UX grader receives the initial or the revised rubric together with the evidence and returns a verdict and a rationale for each dimension. The principles $P$ are restated here as requirements on task rubrics. The analyzer and the fixer receive them in both conditions of the instrument loop, and they receive the constitution $Q$ only in the full-meta-rubric condition.

\subsection*{Initial UX rubric, summarized}
\begin{small}
\noindent The grader gives each of the five dimensions a verdict of ``pass'' or ``fail'' and judges each dimension independently of the others. There is no ``cannot evaluate'': a dimension passes if no problem can be confirmed from the evidence. An output passes overall when at least four of the five dimensions pass.
\begin{itemize}[leftmargin=1.2em,itemsep=1pt,topsep=2pt]
\item Task execution (TE): every requested action is carried out as a workbook change, exactly as the request states.
\item Template and structure (TS): existing structure and formatting are preserved, and new content is placed sensibly.
\item Data integrity (DI): values, formulas, and references are accurate, and the data is not transformed in ways the user did not ask for.
\item Output quality (OQ): content the agent produced is well formatted and legible.
\item Chat response (CR): the reply accurately and concisely explains what was done and where the results are.
\end{itemize}
\end{small}

\subsection*{Revised UX rubric (written under the meta-rubric), summarized}
\begin{small}
\noindent General rules, which apply to every dimension:
\begin{itemize}[leftmargin=1.2em,itemsep=1pt,topsep=2pt]
\item Evidence (\mr{2}): verdicts rest on the evidence provided. A criterion whose evidence is missing is ``cannot evaluate'' and neither passes nor fails its dimension.
\item Severity (\mr{3}): a dimension fails only for a hard failure or a problem that would mislead or block the user. Minor, isolated flaws are noted, not failed.
\item One decision, one place (\mr{4}): each problem is scored in exactly one dimension. An unrequested change or interpretation choice and its non-disclosure are separate problems.
\item Outcomes over methods (\mr{5}): no particular formula, tool, sheet name, or layout is required when another achieves the outcome.
\item Rationales (\mr{9}): each verdict cites the sheet, range, chart, or sentence it relies on, in plain language.
\end{itemize}
\noindent Dimensions:
\begin{itemize}[leftmargin=1.2em,itemsep=1pt,topsep=2pt]
\item Task execution (TE): the workbook delivers the outcome that the request, workbook, and context support; explicit requirements take precedence (\mr{1}).
\item Template and structure (TS): the workbook's structure and conventions are preserved, and new content is placed sensibly.
\item Data integrity (DI): created values are correct and traceable, and results that should stay live are formulas over the source (\mr{7}).
\item Output quality (OQ): created content is legible and well formed; \#\#\# or clipped text in created cells is a hard failure.
\item Chat response (CR): claims match the workbook, results are located, and unrequested changes and interpretation choices are disclosed (\mr{1}, \mr{6}).
\end{itemize}
\noindent An output passes overall only if no dimension fails; ``cannot evaluate'' dimensions are left out.
\end{small}

\subsection*{Meta-rubric principles $P$, as given to the analyzer and fixer}
\begin{small}
\begin{description}[leftmargin=0pt,itemsep=1pt,topsep=2pt]
\item[\mr{1} Intent precedence with disclosure:] the rubric credits every reasonable interpretation the task supports, keeps explicit requirements first, and does not fail a reasonable, disclosed reading of an ambiguous request.
\item[\mr{2} Evidence-gated criteria:] every criterion can be checked from the workbook and the reply, refers only to data that exists, and says what passes.
\item[\mr{3} Severity before counting:] most points go to the core of the task and its hardest parts; a minor, isolated flaw costs only its share of one criterion.
\item[\mr{4} One decision, one locus:] each requirement is scored exactly once; no duplicated or fragmented items.
\item[\mr{5} Outcomes over methods:] grade the resulting values and artifacts, not keystrokes or a particular formula, function, tool, cell, or layout, unless the task explicitly requires it.
\item[\mr{6} Grounded communication:] when the task asks a question or the answer depends on a choice, the rubric checks that the reply answers it and discloses the choice.
\item[\mr{7} Verifiable work:] when results must stay correct as the data changes, the rubric requires formulas over the source rather than pasted values; when the task has a single correct answer, a spot-check of key values anchors correctness.
\item[\mr{8} Context-conditioned presentation:] presentation requirements apply only when the task asks for presentation or when the display could mislead the user.
\item[\mr{9} Auditable criteria:] each criterion is specific enough that two graders would agree on it, and the grading report must follow the rubric and the evidence.
\end{description}
\end{small}

\subsection*{Quality constitution $Q$}
\begin{small}
\noindent Quality constitution (statements about good spreadsheet output). A statement applies to a task only when the task puts it at stake: the requested output needs it, and a plausible answer could fail it in a way that would mislead or slow down the workbook's user. Most tasks put a few statements at stake; some put none.

\smallskip\noindent\textbf{Layout}
\begin{description}[leftmargin=0pt,itemsep=1pt,topsep=1pt]
\item[L1 Placement:] new output is easy to find (a new sheet or a clearly separated area near related data) and does not overwrite or displace existing content. At stake when the task creates output.
\item[L2 Fit:] created values and labels fit their columns, with no \#\#\# and no clipped text. At stake when the task creates values or labels.
\item[L3 Clean-up:] no leftover helper sheets, scratch cells, or temporary columns. At stake when the task creates output.
\end{description}
\smallskip\noindent\textbf{Formatting}
\begin{description}[leftmargin=0pt,itemsep=1pt,topsep=1pt]
\item[F1 Number consistency:] equivalent values share one number format; dates look like dates and percentages like percentages. At stake when the task creates numbers or dates.
\item[F2 Hierarchy:] headers are distinguishable from data and totals from detail rows. At stake when the task creates a table or summary.
\item[F3 Preservation:] existing formatting (table styles, banded rows, fonts, number formats) is preserved unless the task asks to change it. At stake when the task edits an existing data area.
\end{description}
\smallskip\noindent\textbf{Accessibility}
\begin{description}[leftmargin=0pt,itemsep=1pt,topsep=1pt]
\item[A1 Contrast:] text on colored fills stays readable (WCAG 2.1 AA, 4.5:1). At stake when the task asks for colors or highlights.
\item[A2 Not color alone:] meaning conveyed by color is also available another way (a label, a legend, or the reply). At stake when the task asks to highlight or flag.
\item[A3 Alt text:] charts carry alt text that states what they show. At stake when the task asks for a chart.
\end{description}
\smallskip\noindent\textbf{Tables}
\begin{description}[leftmargin=0pt,itemsep=1pt,topsep=1pt]
\item[T1 Headers:] headers name their content in the user's terms. At stake when the task creates a table.
\item[T2 Organization:] one record per row, contiguous, in the requested or a meaningful order. At stake when the task creates or reorganizes a table.
\end{description}
\smallskip\noindent\textbf{Charts}
\begin{description}[leftmargin=0pt,itemsep=1pt,topsep=1pt]
\item[C1 Type:] the chart type fits the comparison or trend the user wants. At stake when the task asks for a chart.
\item[C2 Labels:] the title says what is shown and axes are labeled unless obvious. At stake when the task asks for a chart.
\item[C3 Legibility:] labels, legend, and title do not cover the data, and categories are readable. At stake when the task asks for a chart.
\item[C4 Order and scale:] categories follow a meaningful order (for example descending for a ranking) and bar axes start at zero. At stake when the task asks for a ranked or comparative chart.
\end{description}
\end{small}

\end{document}